\documentclass[pdflatex,sn-mathphys-num]{sn-jnl}
\usepackage{mathrsfs}
\usepackage{graphicx}
\usepackage{multirow}
\usepackage{amsmath,amssymb,amsfonts}
\usepackage{amsthm}
\usepackage[title]{appendix}
\usepackage{xcolor}
\usepackage{textcomp}
\usepackage{manyfoot}
\usepackage{booktabs}
\usepackage{tabularx}
\usepackage{algorithm}
\usepackage{algpseudocode}
\usepackage{listings}
\usepackage[most]{tcolorbox}
\usepackage{tikz}
\newcommand{\orcidlink}[1]{\href{https://orcid.org/#1}{\begin{tikzpicture}[baseline=-0.55ex]
\fill[color={rgb,255:red,166;green,206;blue,57}] (0,0) circle (0.85ex);
\node at (0,0) {\fontsize{5}{5}\selectfont\color{white}\bfseries iD};
\end{tikzpicture}}}
\definecolor{probbeige}{RGB}{166, 124, 66}      
\definecolor{probbeigeLight}{RGB}{247, 240, 226} 
\definecolor{probblue}{RGB}{33, 113, 181}
\definecolor{probblueLight}{RGB}{198, 219, 239}

\theoremstyle{thmstyleone}
\newtheorem{theorem}{Theorem}
\newtheorem{lemma}[theorem]{Lemma}
\theoremstyle{thmstylethree}
\newtheorem{definition}{Definition}

\begin{document}

\title[RL4Motif: RL for Motif-Oriented Profit Maximization]{RL4Motif: Reinforcement learning for motif-oriented profit maximization in social networks}

\author[1]{\fnm{Poonam} \sur{Sharma}\,\orcidlink{0009-0009-2608-9414}}\email{poonam.sharma@iitjammu.ac.in}
\author*[1]{\fnm{Suman} \sur{Banerjee}\,\orcidlink{0000-0003-1761-5944}}\email{suman.banerjee@iitjammu.ac.in}
\affil[1]{\orgdiv{Department of Computer Science and Engineering}, \orgname{Indian Institute of Technology Jammu}, \orgaddress{\city{Jammu}, \postcode{181221}, \state{Jammu and Kashmir}, \country{India}}}

\abstract{Profit Maximization is one of the key problems in social media marketing, where the task is to choose a limited number of highly influential users such that their initial activation leads to the maximum profit. In this paper, we introduce a variant of the Profit Maximization Problem in which the benefits are assigned not to the individual users but to some of the motifs of the network, and the benefit of a motif is earned once the number of its influenced members reaches its activation threshold. The goal is to choose a limited number of users for initial activation (called seed users) within a given budget such that the motif-oriented profit is maximized. Formally, we call this problem the \textsc{Motif-Oriented Profit Maximization} Problem. We show that the problem is NP-hard to solve optimally and that its objective function is neither monotone nor submodular. We propose two solution approaches: RISMotif, a reverse reachable set-based framework that proceeds in three steps, namely KPT estimation and $\mathcal{RR}$ set generation, seed set selection, and motif-oriented profit estimation; and RL4Motif, a deep reinforcement learning-based method that learns the value of a candidate seed node from both the graph structure and the motif structure through a two-channel Structure2Vec network and couples it with a simulation-verified hybrid seed selection. Both proposed methods are analyzed for their time and space requirements and evaluated on four real-world social network datasets under three influence probability settings. The seed sets selected by the proposed approaches earn more profit than the seed sets selected by the existing methods. RL4Motif earns the highest profit in the large majority of the instances, RISMotif is consistently second, and once trained, RL4Motif answers a budget query in seconds where the simulation-based methods need minutes.}


\maketitle

\section{Introduction}\label{Sec:Intro}
In the classical Profit Maximization Problem, the benefit is earned from each influenced user separately. A user who adopts the product adds its own benefit to the profit, whether or not its friends adopt the product too. In many real settings, the benefit comes from a group of users who act together. For example, a group of friends chooses one restaurant for a dinner, and a family or a team buys one shared subscription. A company earns such a benefit only when enough members of the group are convinced. Small and closely connected groups of users that appear often in a social network are called motifs. When the benefit belongs to the motifs, a seed set that influences many users can still earn little profit, if the influenced users are spread over many motifs and do not convince enough members of any one motif. In this paper, we study the profit maximization problem in which the benefit of a motif is earned only when the number of its influenced members reaches the activation threshold of the motif. We propose two solution approaches, namely, a reverse reachable set-based method, RISMotif, and a deep reinforcement learning-based method, RL4Motif.
\par In recent times, \emph{Online Social Networks} play a pivotal role in spreading news, ideas, rumors, etc., and this happens due to the diffusion of information \cite{bakshy2012role,arnaboldi2017online}. People tend to share the information through social media posts, and people who are in the friend (or follower) list may wish to like, share, comment, etc. on the post. If the person is influential, then there is a very high chance that many of the users of the network will come to know about the fact. This phenomenon has been exploited by commercial houses for promoting their brands. For this purpose, they choose a limited number of influential people from the network and distribute free (or discounted) products with the hope that they will spread positive words about the product due to word-of-mouth. This notion is called Viral Marketing through Social Media. In recent times, commercial houses spend a significant portion of their revenue on Social Media advertisements.
\par To study the diffusion process in a social network, several models have been introduced and studied in the literature. Among them, the Independent Cascade Model is the most popular one. In the context of viral marketing, the key computational problem that arises is that given a social network, how can we effectively select a limited number of nodes for initial activation such that the influence gets maximized? Initially, this problem was posed by Domingos and Richardson \cite{domingos2001mining,richardson2002mining}. Later, Kempe et al.~\cite{kempe2003maximizing,DBLP:conf/icalp/KempeKT05} showed that this problem is NP-hard to solve optimally under the IC Model of diffusion, and they proposed a greedy approach that provides a $(1-\frac{1}{e})$-factor approximate solution. The solution approaches that followed can be classified into approximation algorithms \cite{DBLP:conf/kdd/LeskovecKGFVG07}, heuristic solutions \cite{chen2010scalable}, reverse reachable set-based approaches \cite{tang2014influence}, and many more.
\par In practice, social networks are formed by rational human beings, which means if a user is acting as a seed user, then (s)he must be incentivized. Also, in commercial advertising, the key objective is to maximize profit. Hence, the following problem is of immense importance: Given a social network, the cost and benefit of each user, and a fixed budget, how can we select a seed set within the budget to maximize the profit? This problem has been referred to as the Profit Maximization Problem, and in the past decade it has been studied extensively in the literature \cite{lu2012profit,tang2017profit}. In most of the studies, it has been considered that every user of the network has some benefit value that can be earned if the user is influenced. However, as described above, in many settings the benefit belongs to a group of users rather than to an individual user, and to influence a motif it may be sufficient to influence the majority of the users present in it. In this paper, we consider the problem of maximizing the profit of a commercial advertisement by influencing the motifs. We call this problem the \textsc{Motif-Oriented Profit Maximization} Problem. In this problem, we are given a social network where each user is assigned a selection cost, a set of motifs along with their corresponding benefit value, and a budget. This problem asks to choose a subset of nodes within the allocated budget such that the earned profit by maximizing the influence among the motifs is maximized. To the best of our knowledge, we are the first to study the Profit Maximization Problem under the motif-oriented setup.
\par A preliminary version of this work appeared in the proceedings of ICDCIT 2026 \cite{sharma2026reverse}. The conference version proposed the sampling-based method RISMotif. This article extends it with the learning-based method RL4Motif, including its Markov decision process formulation, the two-channel Structure2Vec network over the node--motif structure, the hybrid inference procedure based on two-stage candidate evaluation, and the complexity analysis of its training and inference. The experimental study is also extended with the learning versus non-learning comparison and the execution time study.
\bmhead{Contributions} In particular, we make the following contributions in this paper.
\begin{itemize}
    \item We introduce and study the \textsc{Motif-Oriented Profit Maximization} Problem for which there does not exist any literature, and show that it is NP-hard, with an objective that is neither monotone nor submodular.
    \item We propose RISMotif, a reverse reachable set-based solution approach, with a detailed analysis and illustration.
    \item We propose RL4Motif, a deep reinforcement learning-based solution approach that learns a seed-selection policy through a two-channel Structure2Vec network over both the graph and the motif structure, together with a hybrid inference procedure based on two-stage candidate evaluation.
    \item A number of experiments have been conducted on real-world social network datasets, and the results are compared with the existing methods to show the effectiveness and efficiency of the proposed solution approaches.
\end{itemize}
\bmhead{Organization} The rest of this paper has been organized as follows. Section~\ref{Sec:RW} describes the studies closest to this paper. Section~\ref{Sec:Problem} describes background information and defines the problem formally. Section~\ref{Sec:RISMotif} describes the proposed reverse reachable set-based solution approach RISMotif with a detailed analysis, and Section~\ref{Sec:RL4Motif} describes the proposed reinforcement learning-based method RL4Motif. The experimental evaluation of the proposed solution approaches has been described in Section~\ref{Sec:Experiments}. Finally, Section~\ref{Sec:Conclusion} concludes the paper and gives future research directions.
\section{Related Work} \label{Sec:RW}
The problem studied in this paper lies at the meeting point of influence maximization, profit maximization, and learning-based combinatorial optimization. Section~\ref{Sec:Intro} gives a brief account of the first two directions. In this section, we review the existing studies in more detail and then describe the studies that are closest to this paper.

\par \textbf{Influence maximization.} The Social Influence Maximization Problem asks for a set of $k$ seed nodes whose initial activation maximizes the expected number of influenced nodes. Domingos and Richardson \cite{domingos2001mining,richardson2002mining} posed this problem in the context of viral marketing. Kempe et al. \cite{kempe2003maximizing,DBLP:conf/icalp/KempeKT05} formulated it under the IC Model and the LT Model, showed that it is NP-hard to solve optimally, and proposed a greedy approach that gives a $(1-\frac{1}{e})$-factor approximate solution. Leskovec et al. \cite{DBLP:conf/kdd/LeskovecKGFVG07} reduced the number of marginal gain computations of the greedy approach through lazy evaluations. Chen et al. \cite{chen2010scalable} proposed scalable heuristics for large networks. Tang et al. \cite{tang2014influence} introduced the reverse reachable set-based framework, which keeps the approximation guarantee of the greedy approach and runs in near-linear time. The method RISMotif proposed in this paper belongs to this sampling-based line of work and extends it to a motif-oriented profit objective.

\par \textbf{Profit maximization with approximation guarantees.} The Profit Maximization Problem adds a cost side to the influence objective. Lu and Lakshmanan \cite{lu2012profit} extended the LT Model with prices and valuations and showed that the profit function remains submodular under their model. Tang et al. \cite{tang2017profit} showed that the profit function is not monotone, which makes the problem computationally more challenging than influence maximization, and proposed greedy strategies within a pruning framework. Tang et al. \cite{tang2017profit} proposed the simple greedy and the double greedy frameworks, where the randomized double greedy gives a $\frac{1}{2}$-factor approximation guarantee. Tang et al. \cite{tang2018towards} studied the setting in which the provider also pays a propagation cost for every activated user and showed that this profit is a difference of two submodular functions. Nguyen et al. \cite{DBLP:journals/ton/NguyenTD17} studied cost-aware targeted viral marketing, where every user has a selection cost and a benefit and the seed set must respect a budget, and proposed the BCT algorithm with a $(1-\frac{1}{\sqrt{e}}-\epsilon)$-factor guarantee. Guo and Wu \cite{guo2021continuous} moved the problem to an integer lattice and proposed a lattice-based double greedy algorithm for the resulting DR-submodular objective. Du et al. \cite{du2021nonsubmodular} used the decomposition of the profit into a difference of submodular functions and designed a prune and search algorithm. Gong et al. \cite{gong2024budget} studied the Budget Constrained Profit Maximization Problem and proposed a twin greedy algorithm with a $\frac{1}{4}$-factor guarantee together with a faster threshold decreasing variant. Recently, Guo et al. \cite{guo2026efficient} solved the budgeted problem with reverse reachable sets and proposed a memory-efficient technique to generate them. The guarantees of these studies rest on properties such as submodularity or a DS decomposition of the profit function. These properties do not hold for the motif-oriented profit of this paper, whose objective is neither monotone nor submodular.

\par \textbf{Heuristic solutions and further setups.} Xu et al. \cite{xu2012identifying} modeled the Profit Maximization Problem as a semidefinite program. Banerjee et al. \cite{banerjee2021earned} studied the Earned Benefit Maximization Problem under a budget and proposed an incremental greedy strategy and a hop-based heuristic. Salavati and Abdollahpouri \cite{salavati2019identifying} searched for profitable seed sets with ant colony optimization. The problem has also been studied in several extended setups. Gao et al. \cite{gao2019robust} considered uncertain influence probabilities and proposed a double sandwich algorithm for the robust version. Liu et al. \cite{liu2020profit} considered the distribution of coupons. Du et al. \cite{du2023generalized} studied self-profit and complementary-profit maximization in attributed networks. Li et al. \cite{li2017competitive} and Zhu and Li \cite{zhu2018host} studied the competitive setting, where several companies select seeds in the same network. Aslay et al. \cite{aslay2017revenue} and Han et al. \cite{han2018discount} studied the revenue of social advertising and the allocation of discounts. Huang et al. \cite{huang2020efficient}, Gao et al. \cite{gao2022adaptive} and Chen et al. \cite{chen2022adaptive} studied the adaptive setting, where the seeds are selected one after another using the observed diffusion. In all of these studies, the benefit is earned from each influenced user separately, and none of them considers a benefit that belongs to a motif.

\par \textbf{Group and motif level objectives.} The studies closest to this paper assign the benefit to groups of users instead of individual users. Zhou et al. \cite{NEURIPS2024_f50b83e4} studied motif-oriented influence maximization, where a motif is counted as influenced only when enough of its members are influenced. Their objective is the expected number of influenced motifs. They do not consider selection costs or benefit values, so their problem has no profit side. The sampling parameters of the method RISMotif proposed in this paper follow their setting. Zhu et al. \cite{zhu2019profit,zhu2021non} studied the Group Profit Maximization Problem under the IC Model, in which the benefit is earned from groups of users, and showed that the objective function is neither submodular nor supermodular. Their studies limit the number of seeds and do not consider a selection cost for each seed under a budget. Rao et al. \cite{rao2022union} studied the Union Acceptable Profit Maximization Problem, where the goal is to influence most of the members of an important group. They showed that computing the objective is $\#$P-hard and proposed a data-driven approximation algorithm. None of these studies combines motif level benefits with activation thresholds, individual selection costs, and a budget, which is the setting of this paper.

\par \textbf{Learning-based methods.} A separate line of work learns seed selection policies instead of designing them by hand. Dai et al. \cite{pmlr-v48-daib16} proposed the Structure2Vec network for embedding structured data, and Khalil et al. \cite{3295222.3295382} combined it with deep $Q$-learning to learn greedy policies for combinatorial optimization problems on graphs. The learning-based method of this paper builds on this framework. For diffusion problems, Lin et al. \cite{lin2015learning} proposed a learning-based framework for multi-round competitive influence maximization, and Ali et al. \cite{ali2018boosting} improved reinforcement learning agents for competitive influence maximization with transfer learning. Arya et al. \cite{10.1145/3746252.3761006} used deep reinforcement learning to select diffusion links in closed social networks. Sharma and Banerjee \cite{sharma2026deeppm} proposed a deep learning-based approach for the Profit Maximization Problem with node level benefits. These methods learn over the graph structure alone, and their rewards are node level quantities. In contrast, RL4Motif learns from both the graph structure and the motif structure through a two-channel Structure2Vec network, and its reward is the motif-oriented profit.

\par To the best of our knowledge, no earlier study maximizes a profit that is earned from motifs under activation thresholds and a seed selection budget. This paper addresses this gap with the sampling-based method RISMotif and the learning-based method RL4Motif.
\section{Background and Problem Definition} \label{Sec:Problem}
In this section, we describe the required preliminary concepts and subsequently define our problem formally. The symbols that are used throughout this paper are summarized in Table~\ref{Tab:Symbols}. The scalar hyperparameters of RL4Motif, such as $d_{emb}$, $n_{mp}$, $E_p$, $\vartheta$ and the simulation counts, are listed with their values in Table~\ref{tab:hyper}.

\begin{table}[!htbp]
\centering
\caption{Symbols with their descriptions.}
\label{Tab:Symbols}
\scriptsize
\begin{tabular}{l p{0.62\textwidth}}
\toprule
\textbf{Symbol} & \textbf{Meaning} \\
\midrule
\multicolumn{2}{l}{\textit{Problem setting}} \\
$\mathcal{G}(\mathcal{V}, \mathcal{E}, \mathcal{P})$ & Input social network with vertex set $\mathcal{V}$, edge set $\mathcal{E}$, and influence probability function $\mathcal{P}: \mathcal{E} \longrightarrow (0,1]$ \\
$n$, $m$ & Number of nodes and edges, i.e., $|\mathcal{V}|$ and $|\mathcal{E}|$ \\
$g$, $L(\mathcal{G})$, $\Pr(g)$ & A live graph of $\mathcal{G}$, the set of all live graphs, and the probability of the live graph $g$ \\
$\mathcal{S}$, $\mathcal{S}^{OPT}$ & Seed set and optimal seed set \\
$I(\mathcal{S})$, $\sigma(\mathcal{S})$ & Set of influenced nodes at the end of diffusion and its expected size \\
$\mathcal{C}(\cdot)$, $\mathcal{C}(\mathcal{S})$ & Node selection cost function and the total cost of $\mathcal{S}$ \\
$b(\cdot)$ & Node benefit function \\
$\mathcal{B}$, $\mathbb{B}$ & Budget and the set of budgets \\
$\phi(\mathcal{S})$ & Node-level profit of $\mathcal{S}$ (Equation~\eqref{Eq:NodeProfit}) \\
$\mathcal{M}$, $m_j$ & Set of vertex-disjoint motifs and its $j$-th motif \\
$V(m_j)$, $s_{\mathcal{M}}$ & Vertex set of the motif $m_j$ and the motif size \\
$b_{\mathcal{M}}(\cdot)$ & Motif benefit function \\
$\tau_j$, $\mathcal{T}$ & Activation threshold of the motif $m_j$ and the set of thresholds \\
$I_{m_j}(\mathcal{S})$, $I^{g}_{m_j}(\mathcal{S})$ & Motif activation indicator (Equation~\eqref{Eq:Motif}) and its value on the live graph $g$ \\
$F_{\mathcal{M}}(\mathcal{S})$ & Expected motif-oriented earned benefit of $\mathcal{S}$ \\
$\Phi_{\mathcal{M}}(\mathcal{S})$, $\widehat{\Phi}_{\mathcal{M}}(\mathcal{S})$ & Motif-oriented earned profit (Equation~\eqref{Eq:MotifProfit}) and its simulation-based estimate \\
\midrule
\multicolumn{2}{l}{\textit{RISMotif}} \\
$\mathcal{RR}(v)$, $\mathfrak{R}$ & Reverse reachable set of the node $v$ and the collection of generated $\mathcal{RR}$ sets \\
$N_{\mathcal{RR}}$ & Number of generated $\mathcal{RR}$ sets \\
$\kappa$ & Estimated KPT value \\
$k_{\max}$ & Maximum number of seeds under the budget $\mathcal{B}$ \\
$J_i$ & Number of samples in the $i$-th round of \textsc{EstimateKPT} \\
$\epsilon$ & Sampling accuracy parameter \\
$R$, $\hat{\beta}(\mathcal{S})$ & Number of Monte Carlo simulations and the average influence benefit of $\mathcal{S}$ \\
\midrule
\multicolumn{2}{l}{\textit{RL4Motif}} \\
$s_t$, $\mathcal{S}_t$, $\mathcal{B}'_t$ & State at step $t$, current seed set, and remaining budget \\
$r(\mathcal{S}_t, v)$ & Reward of adding the node $v$ (Equation~\eqref{Eq:Reward}) \\
$\Delta F_{\mathcal{M}}(v \mid \mathcal{S})$, $\Delta\hat{F}_{\mathcal{M}}$ & Marginal motif-oriented benefit of $v$ given $\mathcal{S}$ and its estimate from sampled live graphs \\
$x_v$, $y_{m_j}$ & Feature vectors of the node $v$ and the motif $m_j$ \\
$\mu_v$, $\nu_{m_j}$ & Embeddings of the node $v$ and the motif $m_j$ \\
$\mathbf{A}$ & Row-normalised probability-weighted adjacency matrix \\
$Q_\theta(s,v)$, $Q_{\bar{\theta}}$ & Value network with parameters $\theta$ and the target network \\
$\mathcal{H}$ & Replay buffer \\
$\mathbb{V}$ & Set of inference variants \\
$\mathcal{W}$, $\mathcal{W}_Q$, $\mathcal{W}_D$ & Candidate shortlist and its value-based and degree-based parts \\
\midrule
\multicolumn{2}{l}{\textit{Experiments}} \\
$\overline{\Phi}_{\mathcal{M}}$, $\overline{T}_{\mathrm{exec}}$ & Mean motif-oriented profit and mean execution time \\
\bottomrule
\end{tabular}
\end{table}

\subsection{Preliminaries} \label{Sec:Preliminaries}
A social network is an interconnected structure among a group of people, which has been formally stated in Definition~\ref{Def:SocialNetwork}.
\begin{definition}[Social Network] \label{Def:SocialNetwork}
A social network is represented as a simple, (un)directed, weighted graph $\mathcal{G}(\mathcal{V}, \mathcal{E}, \mathcal{P})$, where the vertex set $\mathcal{V}$ represents the users of the network, the edge set $\mathcal{E}$ represents the social relationships among them, and the edge weight function $\mathcal{P}$ maps each edge to its influence probability, i.e., $\mathcal{P}: \mathcal{E} \longrightarrow (0,1]$.
\end{definition}
We reserve $n$ and $m$ to denote the number of nodes and edges, respectively. For any edge $(u_iu_j) \in \mathcal{E}$, its influence probability is denoted by $\mathcal{P}(u_iu_j)$, and we assume $0 < \mathcal{P}(u_iu_j) \leq 1$. The diffusion of information follows the Independent Cascade (IC) Model, stated in Definition~\ref{Def:IC}.
\begin{definition}[Independent Cascade Model] \label{Def:IC}
As per the IC Model, the diffusion process starts from a set of initially active nodes called seed nodes and proceeds in discrete time steps. An active node at time step $t$ gets a single chance to activate each of its inactive neighbors, and it succeeds with the influence probability of the corresponding edge. A node can change its state from `non-activated' to `activated'; however, it cannot do so vice versa. The diffusion process stops when no more node activation is possible.
\end{definition}
For a seed set $\mathcal{S} \subseteq \mathcal{V}$, $I(\mathcal{S})$ denotes the set of influenced nodes at the end of the diffusion process, and the influence $\sigma(\mathcal{S}) = \mathbb{E}[|I(\mathcal{S})|]$ is its expected size. The diffusion under the IC Model has an equivalent live graph view \cite{kempe2003maximizing}. A live graph $g$ of $\mathcal{G}$ is obtained by keeping each edge $(u_iu_j) \in \mathcal{E}$ independently with probability $\mathcal{P}(u_iu_j)$ and removing it otherwise. $L(\mathcal{G})$ denotes the set of all live graphs of $\mathcal{G}$, and $\Pr(g)$ denotes the probability of the live graph $g$. On one live graph, the influenced nodes are exactly the nodes reachable from $\mathcal{S}$.
\par In a commercial campaign, the seed users need to be incentivized, and every influenced user brings some benefit. These notions are formalized by the cost function $\mathcal{C}: \mathcal{V} \longrightarrow \mathbb{R}^{+}$ and the node benefit function $b: \mathcal{V} \longrightarrow \mathbb{R}^{+}$. For a seed set $\mathcal{S}$, we write $\mathcal{C}(\mathcal{S}) = \sum_{u \in \mathcal{S}} \mathcal{C}(u)$ for its total selection cost, and the selection is constrained by a fixed budget $\mathcal{B}$, i.e., $\mathcal{C}(\mathcal{S}) \leq \mathcal{B}$. The earned profit of $\mathcal{S}$ is the expected earned benefit minus the selection cost, as stated in Equation~\eqref{Eq:NodeProfit}.
\begin{equation} \label{Eq:NodeProfit}
\phi(\mathcal{S}) = \mathbb{E}\left[\sum_{v \in I(\mathcal{S})} b(v)\right] - \sum_{u \in \mathcal{S}} \mathcal{C}(u)
\end{equation}
The Profit Maximization Problem asks to choose a seed set $\mathcal{S}$ with $\mathcal{C}(\mathcal{S}) \leq \mathcal{B}$ such that $\phi(\mathcal{S})$ is maximized \cite{lu2012profit,tang2017profit}. Only the selection cost of the seed users is subtracted from the benefit.
\subsection{Motifs}
\begin{figure}[!htbp]
  \centering
  \includegraphics[width=\linewidth]{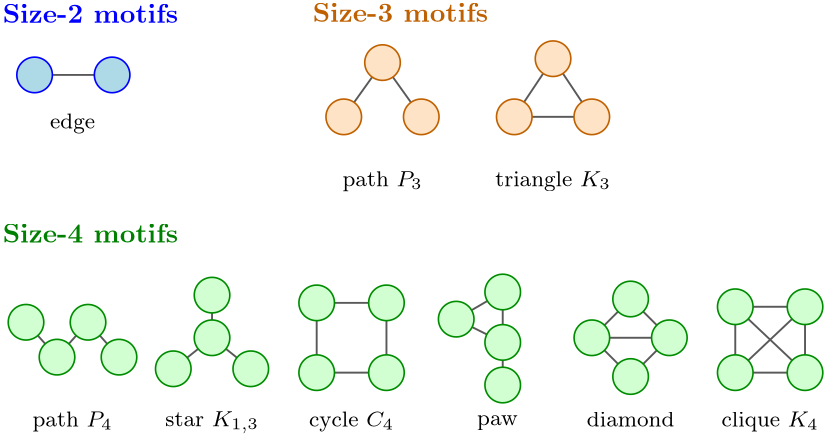}
  \caption{The types of Motifs in different sizes.}
  \label{Fig:MotifTypes}
\end{figure}

\begin{figure}[!ht]
  \centering
  \includegraphics[width=0.6\textwidth]{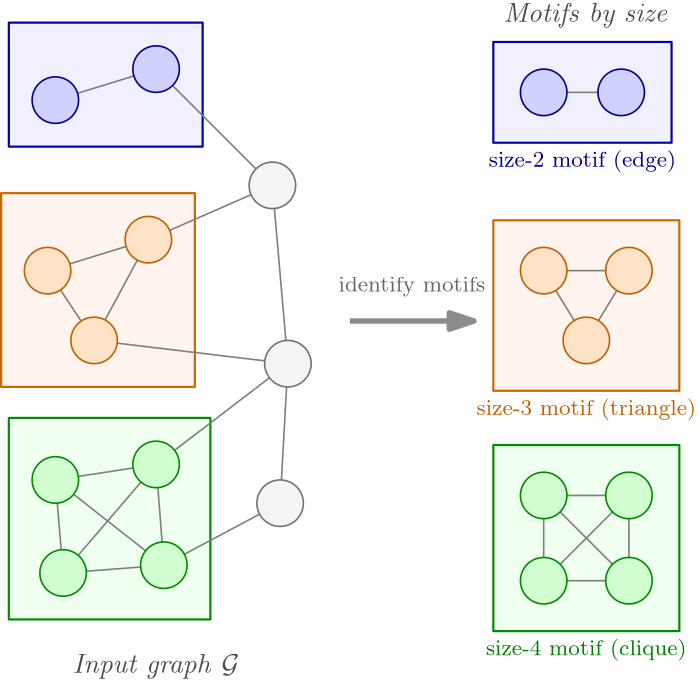}
  \caption{The Motifs in an Input Graph.}
  \label{Fig:MotifGraph}
\end{figure}

In graph data analytics, there has always been an interest in understanding how large networks (e.g., Social Networks, Biological Networks, etc.) have been formed. It has been found that a large network is formed using small networks as a building block, which is also called a Motif, as stated in Definition \ref{Def:Motif}. Figure~\ref{Fig:MotifTypes} shows the types of motifs of different sizes, and Figure~\ref{Fig:MotifGraph} shows the motif instances present in an example input graph.
\begin{definition}[Motif] \label{Def:Motif}
A motif is a subgraph that appears significantly more often in a real network than would be expected in a randomized network with the same number of nodes and edges.
\end{definition}
\subsection{Motif-Oriented Profit Maximization}
The Profit Maximization Problem of Section~\ref{Sec:Preliminaries} assigns a benefit to every individual node. As mentioned in Section \ref{Sec:Intro}, in this paper we study the Motif-Oriented Profit Maximization Problem. In this problem, we assume that along with the input social network $\mathcal{G}(\mathcal{V}, \mathcal{E}, \mathcal{P})$, we are also given a set of motifs $\mathcal{M}=\{m_1, m_2, \ldots, m_{|\mathcal{M}|}\}$ and a motif benefit function $b_{\mathcal{M}}$ that maps each of the motifs to its corresponding benefit value, i.e., $b_{\mathcal{M}}: \mathcal{M} \longrightarrow \mathbb{R}^{+}$. For any arbitrary motif $m_j \in \mathcal{M}$, $|V(m_j)|$ denotes the number of vertices that the motif contains. The associated benefit with the motif is denoted by $b_{\mathcal{M}}(m_j)$. We assume that the motifs in $\mathcal{M}$ are vertex-disjoint, i.e., $V(m_i) \cap V(m_j) = \emptyset$ for all $i \neq j$.\footnote{A vertex-disjoint set of motif instances is obtained by scanning the mined instances and greedily keeping an instance only if it shares no node with a previously kept one.} The benefit of a motif is the aggregate benefit of its constituent nodes, i.e., $b_{\mathcal{M}}(m_j) = \sum_{v \in V(m_j)} b(v)$, where $b$ is the node benefit function of Section~\ref{Sec:Preliminaries}. This benefit can be earned if the motif is influenced. Now, how do we decide whether a motif has been influenced or not? This depends on the influence model. In this paper, we assume that a threshold has been given for each motif, and a motif is influenced if at least the threshold number of its nodes are influenced. For the motif $m_j \in \mathcal{M}$, its threshold is denoted by $\tau_j$, with $1 \leq \tau_j \leq |V(m_j)|$. Given a seed set $\mathcal{S} \subseteq \mathcal{V}$, for every motif $m_j \in \mathcal{M}$, we define an indicator boolean variable $I_{m_j}(\mathcal{S})$ which takes the value $1$ if the motif is influenced and $0$, otherwise. This has been mentioned in Equation~\eqref{Eq:Motif}.
\begin{equation} \label{Eq:Motif}
  I_{m_j}(\mathcal{S}) =
  \begin{cases}
    1, & \text{if } |I(\mathcal{S}) \cap V(m_j)| \geq \tau_j \\
    0, & \text{ otherwise }
  \end{cases}
\end{equation}
Now, we define the notion of Motif-Oriented Earned Profit by a given seed set, which is stated in Definition \ref{Def:MotifProfit}.

\begin{definition}[Motif-Oriented Earned Profit] \label{Def:MotifProfit}
Given a Social Network $\mathcal{G}(\mathcal{V}, \mathcal{E}, \mathcal{P})$, a seed set $\mathcal{S}$, and a set of motifs $\mathcal{M}=\{m_1, m_2, \ldots, m_{|\mathcal{M}|}\}$ with the corresponding motif benefit function $b_{\mathcal{M}}: \mathcal{M} \longrightarrow \mathbb{R}^{+}$, a threshold $\tau_j$ for each motif $m_j \in \mathcal{M}$ (with $1 \leq \tau_j \leq |V(m_j)|$), and the cost function $\mathcal{C}: \mathcal{V} \longrightarrow \mathbb{R}^{+}$, the motif-oriented earned profit by the seed set $\mathcal{S}$ is defined as the difference between the expected motif-oriented earned benefit by the seed set and the cost of the seed set. This has been mathematically represented in Equation~\eqref{Eq:MotifProfit}.
\begin{equation} \label{Eq:MotifProfit}
    \Phi_{\mathcal{M}}(\mathcal{S})= \underset{g \in L(\mathcal{G})}{\sum} \ \Pr(g) \underset{m_j \in \mathcal{M}}{\sum} \ I^{g}_{m_j}(\mathcal{S}) \cdot b_{\mathcal{M}}(m_j) - \underset{u \in \mathcal{S}}{\sum} \ \mathcal{C}(u)
\end{equation}
\end{definition}
Here, $I^{g}_{m_j}(\mathcal{S})$ denotes the indicator of Equation~\eqref{Eq:Motif} evaluated on the live graph $g$. As in the Profit Maximization Problem of Section~\ref{Sec:Preliminaries}, only the selection cost of the seed users is subtracted from the benefit.
\begin{theorem}
Given a Social Network $\mathcal{G}(\mathcal{V}, \mathcal{E}, \mathcal{P})$, a seed set $\mathcal{S}$, and a set of motifs $\mathcal{M}=\{m_1, m_2, \ldots, m_{|\mathcal{M}|}\}$, accurately computing the motif-oriented earned profit is a \#P-Complete Problem.
\end{theorem}
In commercial advertising, it is important to choose the seed set effectively. Within the allocated budget, we formally state the Motif-Oriented Profit Maximization Problem in Definition \ref{Def:Problem}.

\begin{definition}[Motif-Oriented Profit Maximization Problem] \label{Def:Problem}
Given a Social Network $\mathcal{G}(\mathcal{V}, \mathcal{E}, \mathcal{P})$, a set of motifs $\mathcal{M}=\{m_1, m_2, \ldots, m_{|\mathcal{M}|}\}$ with the corresponding motif benefit function $b_{\mathcal{M}}: \mathcal{M} \longrightarrow \mathbb{R}^{+}$, a threshold $\tau_j$ for each motif $m_j \in \mathcal{M}$ (with $1 \leq \tau_j \leq |V(m_j)|$), a cost function $\mathcal{C}: \mathcal{V} \longrightarrow \mathbb{R}^{+}$, and a fixed budget $\mathcal{B}$, this problem asks to choose a seed set that maximizes the Motif-Oriented Earned Profit (Definition \ref{Def:MotifProfit}) subject to the total cost of the seed set being at most the budget. Mathematically, this problem has been stated in Equation~\eqref{Eq:Problem}.
\begin{equation} \label{Eq:Problem}
    \mathcal{S}^{OPT} \longleftarrow \underset{\mathcal{S} \subseteq \mathcal{V} \text{ and } \underset{u \in \mathcal{S}}{\sum} \mathcal{C}(u) \leq \mathcal{B}}{\operatorname{arg\,max}} \ \Phi_{\mathcal{M}}(\mathcal{S})
\end{equation}
\end{definition}

\begin{tcolorbox}[enhanced, colback=probbeigeLight, colframe=probbeige,
  boxrule=0.8pt, arc=3pt, left=6pt, right=6pt, top=4pt, bottom=4pt,
  title=\textbf{\textsc{Motif-Oriented Profit Maximization (MOPM)}},
  colbacktitle=probbeige, coltitle=white, center title]
\textbf{Input:} A social network $\mathcal{G}(\mathcal{V}, \mathcal{E}, \mathcal{P})$, a set of vertex-disjoint motifs $\mathcal{M}=\{m_1, m_2, \ldots, m_{|\mathcal{M}|}\}$ with a motif-benefit function $b_{\mathcal{M}}: \mathcal{M} \longrightarrow \mathbb{R}^{+}$, a threshold $\tau_j$ for each motif $m_j \in \mathcal{M}$ with $1 \leq \tau_j \leq |V(m_j)|$, a cost function $\mathcal{C}: \mathcal{V} \longrightarrow \mathbb{R}^{+}$, and a budget $\mathcal{B}$.
\tcblower
\textbf{Output:} A seed set $\mathcal{S} \subseteq \mathcal{V}$ with total cost at most the budget, that is $\sum_{u \in \mathcal{S}} \mathcal{C}(u) \leq \mathcal{B}$.

\medskip
\noindent\textbf{Objective:} Maximize the motif-oriented earned profit $\Phi_{\mathcal{M}}(\mathcal{S})$,
\begin{equation*}
    \mathcal{S}^{OPT} \longleftarrow \underset{\mathcal{S} \subseteq \mathcal{V} \text{ and } \underset{u \in \mathcal{S}}{\sum} \mathcal{C}(u) \leq \mathcal{B}}{\operatorname{arg\,max}} \ \Phi_{\mathcal{M}}(\mathcal{S})
\end{equation*}
\end{tcolorbox}

\begin{figure}[!htbp]
  \centering
  \includegraphics[width=\linewidth]{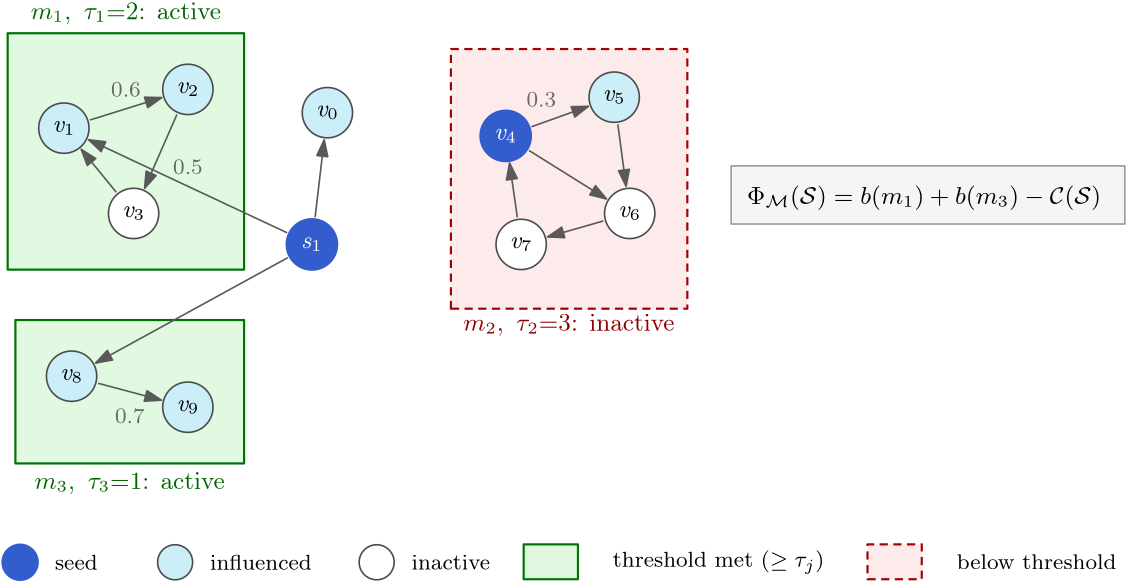}
  \caption{The influencing of Motifs by a seed set in the diffusion process for Motif-Oriented Profit Maximization.}
  \label{Fig:MotifExample}
\end{figure}

Figure~\ref{Fig:MotifExample} illustrates how a seed set influences the motifs during the diffusion process.
As mentioned in \cite{lu2012profit}, the Profit Maximization Problem is NP-hard. Motif-Oriented Profit Maximization Problem is a generalization of the Profit Maximization Problem; hence, Motif-Oriented Profit Maximization Problem will also remain NP-hard. This has been formally stated in Theorem \ref{Th:Hardness}.
\begin{theorem} \label{Th:Hardness}
    Given a Social Network $\mathcal{G}(\mathcal{V}, \mathcal{E}, \mathcal{P})$, a set of motifs $\mathcal{M} = \{m_1, m_2,\allowbreak \ldots,\allowbreak m_{|\mathcal{M}|}\}$ with the corresponding motif benefit function $b_{\mathcal{M}}: \mathcal{M} \longrightarrow \mathbb{R}^{+}$, cost function $\mathcal{C}: \mathcal{V} \longrightarrow \mathbb{R}^{+}$, and a fixed budget $\mathcal{B}$, finding an optimal seed set to maximize the Motif-Oriented Earned Profit is NP-hard.
    \[
    \mathcal{S}^{OPT}=\arg\max_{\mathcal{S}\subseteq \mathcal{V},\ \mathcal{C}(\mathcal{S})\le \mathcal{B}} \Phi_{\mathcal{M}}(\mathcal{S})
    \]
\end{theorem}
\begin{proof}
We reduce the classical Profit Maximization Problem to Motif-Oriented Profit Maximization.
In the classical Profit Maximization Problem, every node $v\in\mathcal{V}$ has a benefit $b(v)$, and the objective is the profit of Equation~\eqref{Eq:NodeProfit},
\[
\phi(\mathcal{S})=\mathbb{E}\left[\sum_{v\in I(\mathcal{S})} b(v)\right]-\mathcal{C}(\mathcal{S}).
\]
Now create a motif-oriented instance as follows. For every node $v\in\mathcal{V}$, create a singleton motif
\[
m_v=\{v\}.
\]
Set
\[
\tau_v=1,
\qquad
b_{\mathcal{M}}(m_v)=b(v).
\]
Since every motif contains exactly one node, all motifs are vertex-disjoint.
A motif $m_v$ is activated if and only if node $v$ is influenced. Therefore,
\[
F_{\mathcal{M}}(\mathcal{S})=\mathbb{E}\left[\sum_{v\in I(\mathcal{S})} b(v)\right].
\]
Hence,
\[
\Phi_{\mathcal{M}}(\mathcal{S})=F_{\mathcal{M}}(\mathcal{S})-\mathcal{C}(\mathcal{S})=\phi(\mathcal{S}).
\]
Thus, the classical Profit Maximization Problem is a special case of Motif-Oriented Profit Maximization. Since the classical Profit Maximization Problem is NP-hard, Motif-Oriented Profit Maximization is also NP-hard.
\end{proof}
\subsubsection{Properties of the Motif-Oriented Profit Function}
Let $\mathcal{S}$ be the seed set and $g$ be a live graph generated under the IC model. It is useful to separate the expected motif-oriented benefit from the profit. Let us define it as follows (i.e., the first term of Equation~\eqref{Eq:MotifProfit}):
\[
F_{\mathcal{M}}(\mathcal{S})=\mathbb{E}_{g\sim \mathrm{IC}}\left[\sum_{m_j\in \mathcal{M}} I_{m_j}^{g}(\mathcal{S})\,b_{\mathcal{M}}(m_j)\right].
\]
Then the motif-oriented profit is
\[
\Phi_{\mathcal{M}}(\mathcal{S})=F_{\mathcal{M}}(\mathcal{S})-\mathcal{C}(\mathcal{S}),
\qquad \text{where} \quad
\mathcal{C}(\mathcal{S})=\sum_{u\in \mathcal{S}} \mathcal{C}(u).
\]
\begin{lemma}
The motif-oriented profit function
\[
\Phi_{\mathcal{M}}(\mathcal{S})=F_{\mathcal{M}}(\mathcal{S})-\mathcal{C}(\mathcal{S})
\]
is not necessarily monotone.
\end{lemma}
\begin{proof}
Consider a node $u$ that does not influence any motif node. Let $\mathcal{S}=\emptyset$. Then
\[
\Phi_{\mathcal{M}}(\emptyset)=0.
\]
Now add $u$. Since $u$ activates no motif,
\[
F_{\mathcal{M}}(\{u\})=0.
\]
However, $u$ has positive cost $\mathcal{C}(u)>0$. Therefore,
\[
\Phi_{\mathcal{M}}(\{u\})=0-\mathcal{C}(u)<0.
\]
Hence,
\[
\Phi_{\mathcal{M}}(\{u\})<\Phi_{\mathcal{M}}(\emptyset).
\]
Adding a node can decrease the profit. Therefore, $\Phi_{\mathcal{M}}$ is not necessarily monotone.
\end{proof}
\begin{lemma}
The motif-oriented profit function
\[
\Phi_{\mathcal{M}}(\mathcal{S})=F_{\mathcal{M}}(\mathcal{S})-\mathcal{C}(\mathcal{S})
\]
is not submodular in general.
\end{lemma}
\begin{proof}
We give a counterexample.
Consider a deterministic directed graph with nodes
\[
u_1,u_2,u_3,u_4.
\]
Let the edges be
\[
u_1\rightarrow u_3,
\qquad
u_2\rightarrow u_4,
\]
with probability $1$. Let there be one motif
\[
m_1=\{u_3,u_4\},
\]
with benefit
\[
b_{\mathcal{M}}(m_1)=1,
\]
and threshold
\[
\tau=2.
\]
Thus, the motif gives benefit only if both $u_3$ and $u_4$ are activated.
Choose
\[
\mathcal{S}'=\emptyset,
\qquad
\mathcal{S}''=\{u_1\},
\qquad
v=u_2.
\]
Clearly, $\mathcal{S}'\subseteq \mathcal{S}''$.
First, compute the marginal gain of adding $u_2$ to $\mathcal{S}'$:
\[
F_{\mathcal{M}}(\mathcal{S}'\cup\{u_2\})-F_{\mathcal{M}}(\mathcal{S}')=F_{\mathcal{M}}(\{u_2\})-F_{\mathcal{M}}(\emptyset).
\]
Seed $u_2$ activates only $u_4$. Since the threshold is $2$, the motif is not activated. Hence,
\[
F_{\mathcal{M}}(\{u_2\})=0,
\qquad
F_{\mathcal{M}}(\emptyset)=0.
\]
Therefore,
\[
F_{\mathcal{M}}(\mathcal{S}'\cup\{u_2\})-F_{\mathcal{M}}(\mathcal{S}')=0.
\]
Now compute the marginal gain of adding $u_2$ to $\mathcal{S}''=\{u_1\}$:
\[
F_{\mathcal{M}}(\mathcal{S}''\cup\{u_2\})-F_{\mathcal{M}}(\mathcal{S}'')=F_{\mathcal{M}}(\{u_1,u_2\})-F_{\mathcal{M}}(\{u_1\}).
\]
Seed $u_1$ activates $u_3$, and seed $u_2$ activates $u_4$. Therefore, with $\{u_1,u_2\}$ both $u_3$ and $u_4$ are activated, and the motif is activated:
\[
F_{\mathcal{M}}(\{u_1,u_2\})=1.
\]
But with only $\{u_1\}$, only $u_3$ is activated, so
\[
F_{\mathcal{M}}(\{u_1\})=0.
\]
Thus,
\[
F_{\mathcal{M}}(\mathcal{S}''\cup\{u_2\})-F_{\mathcal{M}}(\mathcal{S}'')=1.
\]
Hence,
\[
F_{\mathcal{M}}(\mathcal{S}'\cup\{u_2\})-F_{\mathcal{M}}(\mathcal{S}')
<
F_{\mathcal{M}}(\mathcal{S}''\cup\{u_2\})-F_{\mathcal{M}}(\mathcal{S}'').
\]
This violates the diminishing returns condition required for submodularity, which requires
\[
F_{\mathcal{M}}(\mathcal{S}'\cup\{v\})-F_{\mathcal{M}}(\mathcal{S}')
\ge
F_{\mathcal{M}}(\mathcal{S}''\cup\{v\})-F_{\mathcal{M}}(\mathcal{S}'').
\]
Therefore, $F_{\mathcal{M}}$ is not submodular in general. The seed cost function
\[
\mathcal{C}(\mathcal{S})=\sum_{u\in \mathcal{S}} \mathcal{C}(u)
\]
is modular. Subtracting a modular function from a non-submodular function does not necessarily make the resulting function submodular.
In the same counterexample, the marginal cost of adding node $u_2$ is the same in both comparisons:
\[
\mathcal{C}(\mathcal{S}'\cup\{u_2\})-\mathcal{C}(\mathcal{S}')=\mathcal{C}(u_2),
\]
and
\[
\mathcal{C}(\mathcal{S}''\cup\{u_2\})-\mathcal{C}(\mathcal{S}'')=\mathcal{C}(u_2).
\]
Therefore, the cost term cancels when comparing the two marginal gains. The same violation of the diminishing returns condition remains. Hence, $\Phi_{\mathcal{M}}$ is not submodular in general.
\end{proof}

\section{Proposed Solution Approaches}
In this section, we describe the two proposed solution approaches: RISMotif, which is based on reverse reachable sets (Section~\ref{Sec:RISMotif}), and RL4Motif, which is based on deep reinforcement learning (Section~\ref{Sec:RL4Motif}).
\subsection{RISMotif: A Sampling-Based Approach} \label{Sec:RISMotif}
Our first proposed solution approach, which we call RISMotif, is based on the notion of the reverse reachable ($\mathcal{RR}$) set, which has been stated in Definition~\ref{Def:RRSet}.
\begin{definition}[Reverse Reachable Set \cite{tang2014influence}] \label{Def:RRSet}
Given a social network $\mathcal{G}(\mathcal{V}, \mathcal{E}, \mathcal{P})$, a live graph $g \in L(\mathcal{G})$ and a node $v$, the reverse reachable set of $v$ is denoted by $\mathcal{RR}(v)$ and defined as the set of nodes from which there exists a directed path to the node $v$ in $g$, as stated in Equation~\eqref{Eq:RRSet}.
\begin{equation} \label{Eq:RRSet}
    \mathcal{RR}(v)=\{u : \text{there exists a path from } u \text{ to } v \text{ in } g\}
\end{equation}
\end{definition}
A seed set influences $v$ on the live graph $g$ exactly when it intersects $\mathcal{RR}(v)$, so a collection of $\mathcal{RR}$ sets sampled from random live graphs estimates the influence of every candidate seed set at once \cite{tang2014influence}.
\begin{algorithm}[!htbp]
\caption{RISMotif: Motif-Oriented RIS Framework}
\label{Algo:RISMotif}
\begin{algorithmic}[1]
\Statex \textbf{Input:} Graph $\mathcal{G}(\mathcal{V}, \mathcal{E}, \mathcal{P})$, Cost function $\mathcal{C}(\cdot)$, Node-benefit function $b(\cdot)$, Motif set $\mathcal{M}$ with motif-benefit function $b_{\mathcal{M}}(\cdot)$, Budgets $\mathbb{B}$, Thresholds $\mathcal{T}$, Simulation count $R$
\Statex \textbf{Output:} Seed set $\mathcal{S} \subseteq \mathcal{V}$
\For{each budget $\mathcal{B} \in \mathbb{B}$}
    \State $k_{\max} \gets \left\lfloor \mathcal{B} / \min_v \mathcal{C}(v) \right\rfloor$
    \State $\kappa \gets \textsc{EstimateKPT}(\mathcal{G}, k_{\max}, \mathcal{C}, b)$
    \State $N_{\mathcal{RR}} \gets \textsc{ComputeTheta}(\kappa, |\mathcal{V}|, k_{\max})$
    \State $\mathfrak{R} \gets \textsc{GenerateRRsets}(N_{\mathcal{RR}}, \mathcal{G})$
    \State $\mathcal{S} \gets \textsc{GreedySeedSelection}(\mathfrak{R}, \mathcal{C}, \mathcal{B})$
    \State Perform $R$ Monte Carlo simulations of diffusion from $\mathcal{S}$ to obtain $\{A_1, A_2, \dots, A_R\}$
    \State Compute average influence benefit: $\hat{\beta}(\mathcal{S}) \gets \frac{1}{R} \sum_{i=1}^R \sum_{v \in A_i} b(v)$
    \For{each threshold $\tau \in \mathcal{T}$}
        \State $\textsc{MotifProfit} \gets \textsc{ComputeMotifProfit}(\{A_i\}, \mathcal{M}, b_{\mathcal{M}}, \tau, \mathcal{C}(\mathcal{S}))$
        \State Log result: Budget $\mathcal{B}$, Seed set $\mathcal{S}$, $\hat{\beta}(\mathcal{S})$, MotifProfit, $N_{\mathcal{RR}}$, $\kappa$
    \EndFor
\EndFor
\end{algorithmic}
\end{algorithm}
The Reverse Influence Sampling (RIS) framework enhances classical influence maximization by incorporating motif-aware evaluation. It consists of three main parts: (i) estimation of KPT and generation of $\mathcal{RR}$ sets, (ii) greedy node selection for the seed set, and (iii) computation of motif-oriented profit. Algorithm~\ref{Algo:RISMotif} illustrates this process. Given a graph $\mathcal{G}(\mathcal{V}, \mathcal{E}, \mathcal{P})$, node cost $\mathcal{C}(\cdot)$, node benefit $b(\cdot)$, motif set $\mathcal{M}$ with motif benefit $b_{\mathcal{M}}(\cdot)$, budgets $\mathbb{B}$, thresholds $\mathcal{T}$, and simulation count $R$, the algorithm iteratively processes each budget $\mathcal{B}$. For each budget, it estimates the maximum number of seeds $k_{\max}$ and computes the influence lower bound $\kappa$ (the KPT estimate) using the \textsc{EstimateKPT} procedure (Line~3). This value determines the required number of reverse reachable sets $N_{\mathcal{RR}}$ (Line~4). $\mathcal{RR}$ sets are generated (\textsc{GenerateRRsets}, Line~5), and a greedy strategy then selects the seed set $\mathcal{S}$ under the budget constraint (Line~6). The diffusion process is simulated $R$ times to obtain the average influence benefit $\hat{\beta}(\mathcal{S})$ (Lines~7--8). Finally, for each threshold $\tau$, motifs activated in the simulations are identified, their motif-oriented profit is computed (\textsc{ComputeMotifProfit}, Line~10), and results such as seed sets, influence benefit, motif profit, and sampling parameters are recorded (Line~11).
\subsubsection{Part (i): Estimation of KPT and Generation of \texorpdfstring{$\mathcal{RR}$}{RR} sets}
\begin{algorithm}[!htbp]
\caption{EstimateKPT}
\label{Algo:EstimateKPT}
\begin{algorithmic}[1]
\Statex \textbf{Input:} Graph $\mathcal{G}(\mathcal{V}, \mathcal{E} , \mathcal{P})$, Maximum seed count $k_{\max}$, Cost function $\mathcal{C}(\cdot)$, Node-benefit function $b(\cdot)$
\Statex \textbf{Output:} Estimated KPT value $\kappa$
\State $n \gets |\mathcal{V}|$, $m \gets |\mathcal{E}|$
\State Define $p_v \propto \frac{b(v)}{\mathcal{C}(v)}$ for all $v$
\For{$i = 1$ to $\log_2(n) - 1$}
    \State $J_i \gets$ Required samples at round $i$
    \State Initialize $\mathit{sum} \gets 0$
    \For{$j = 1$ to $J_i$}
        \State Sample node $v$ using $p_v$
        \State Generate $\mathcal{RR}(v)$ set
        \State Estimate $\kappa_v = 1 - (1 - (\text{$|\mathcal{RR}(v)|$} / m))^{k_{\max}}$
        \State $\mathit{sum} \gets \mathit{sum} + \kappa_v$
    \EndFor
    \If{$\frac{\mathit{sum}}{J_i} > \frac{1}{2^i}$}
        \State \Return $\kappa = \frac{n \cdot \mathit{sum}}{2 J_i}$
    \EndIf
\EndFor
\State \Return $\kappa = 1$
\end{algorithmic}
\end{algorithm}
The \textsc{EstimateKPT} procedure (Algorithm~\ref{Algo:EstimateKPT}) estimates the KPT value, a key parameter for determining the number of reverse reachable ($\mathcal{RR}$) sets needed in RIS-based algorithms. It first identifies the number of nodes $n = |\mathcal{V}|$ and edges $m = |\mathcal{E}|$ (Line~1). To emphasize nodes with higher influence, an importance sampling distribution is defined with probabilities proportional to $b(v)/\mathcal{C}(v)$ (Line~2). The estimation runs iteratively over logarithmic rounds $i = 1$ to $\log_2(n) - 1$ (Line~3). In each round, the required number of samples $J_i$ is set (Line~4), and the inner loop draws them (Line~6): for each sample a node $v$ is selected (Line~7), its $\mathcal{RR}$ set $\mathcal{RR}(v)$ is generated (Line~8), and the contribution $\kappa_v = 1 - (1 - |\mathcal{RR}(v)|/m)^{k_{\max}}$ is computed (Line~9). The results are aggregated (Line~10), and the average $\tfrac{\mathit{sum}}{J_i}$ is compared with $1/2^i$ (Line~12). If satisfied, the algorithm returns $\kappa = \tfrac{n \cdot \mathit{sum}}{2J_i}$ (Line~13); otherwise, if no threshold is met in any round, it returns $\kappa = 1$ (Line~16).
\paragraph{Complexity Analysis of Algorithm~\ref{Algo:EstimateKPT}} In Algorithm~\ref{Algo:EstimateKPT}, the main cost lies in the inner loop (Lines~6--11), where each of the $J_i$ samples requires generating an $\mathcal{RR}$ set. A single $\mathcal{RR}$ set generation may, in the worst case, traverse all $n = |\mathcal{V}|$ nodes and $m = |\mathcal{E}|$ edges. The outer loop (Line~3) executes for $\mathcal{O}(\log n)$ rounds, so the overall time complexity is $\mathcal{O}\!\left((n+m)\log n\right)$, as proved in \cite{NEURIPS2024_f50b83e4}. The space complexity is $\mathcal{O}(n+m)$, dominated by storing the graph and temporary $\mathcal{RR}$ sets. Hence, Theorem~\ref{Th:EstimateKPT} holds.
\begin{theorem}[Complexity of EstimateKPT] \label{Th:EstimateKPT}
The time and space complexity of Algorithm~\ref{Algo:EstimateKPT} are $\mathcal{O}((n+m)\log n)$ and $\mathcal{O}(n+m)$, respectively.
\end{theorem}
\begin{algorithm}[!htbp]
\caption{GenerateRRsets}
\label{Algo:GenerateRRsets}
\begin{algorithmic}[1]
\Statex \textbf{Input:} $N_{\mathcal{RR}}$, $\mathcal{G}(\mathcal{V}, \mathcal{E}, \mathcal{P})$
\Statex \textbf{Output:} Set of $\mathcal{RR}$ sets $\mathfrak{R}$
\State Sample $N_{\mathcal{RR}}$ start nodes using importance probabilities
\State For each node, perform reverse BFS
\State \Return $\mathfrak{R}$
\end{algorithmic}
\end{algorithm}
The \textsc{GenerateRRsets} procedure (Algorithm~\ref{Algo:GenerateRRsets}) generates a collection of Reverse Reachable ($\mathcal{RR}$) sets, the core data structure in RIS-based influence maximization. The number of sets is given by $N_{\mathcal{RR}} = \frac{(8 + 2\epsilon)\, n \,(\,\log n + \log \tbinom{n}{k_{\max}} + \log 2\,)}{\kappa\,\epsilon^{2}}$, with $\epsilon = 0.3$ and with the confidence parameter set to $1$, as in \cite{NEURIPS2024_f50b83e4}, where $\kappa$ is the KPT value estimated by Algorithm~\ref{Algo:EstimateKPT}. Given $N_{\mathcal{RR}}$, the algorithm samples nodes using an importance distribution proportional to their influence potential (Line~1). For each sampled node, a reverse BFS is performed (Line~2) to identify nodes that could reach it under the IC diffusion model. After all samples are processed, the complete set of $N_{\mathcal{RR}}$ many $\mathcal{RR}$ sets in $\mathfrak{R}$ is returned (Line~3) for evaluating seed coverage in later steps.
\paragraph{Complexity Analysis of Algorithm~\ref{Algo:GenerateRRsets}} In Algorithm~\ref{Algo:GenerateRRsets}, each $\mathcal{RR}$ set is constructed by performing a reverse breadth-first search (BFS) on a randomly sampled live-edge graph under the IC model (Line~2). A single reverse BFS may, in the worst case, traverse all $n = |\mathcal{V}|$ nodes and $m = |\mathcal{E}|$ edges of the graph, leading to a cost of $\mathcal{O}(n+m)$ per $\mathcal{RR}$ set. Since the algorithm generates $N_{\mathcal{RR}}$ many $\mathcal{RR}$ sets, the total worst-case time complexity is $\mathcal{O}(N_{\mathcal{RR}} (n+m))$. The space complexity is $\mathcal{O}(N_{\mathcal{RR}} \cdot |\mathcal{RR}|)$ = $\mathcal{O}(N_{\mathcal{RR}} \cdot n)$ (when in the worst case, the size of an $\mathcal{RR}$ set is $n$), for storing all generated $\mathcal{RR}$ sets. Hence, Theorem~\ref{Th:GenerateRRsets} holds.
\begin{theorem}[Complexity of GenerateRRsets] \label{Th:GenerateRRsets}
The time and space complexity of Algorithm~\ref{Algo:GenerateRRsets} are $\mathcal{O}(N_{\mathcal{RR}}\,(n+m))$ and $\mathcal{O}(N_{\mathcal{RR}} \cdot n)$, respectively.
\end{theorem}
\subsubsection{Part (ii): Greedy-Based approach for node selection of the seed set}
\begin{algorithm}[!htbp]
\caption{GreedySeedSelection}
\label{Algo:GreedySeedSelection}
\begin{algorithmic}[1]
\Statex \textbf{Input:} $\mathcal{RR}$ sets $\mathfrak{R}$, Cost function $\mathcal{C}(\cdot)$, Budget $\mathcal{B}$
\Statex \textbf{Output:} Seed set $\mathcal{S}$
\State Initialize $\mathcal{S} \gets \emptyset$, RemainingBudget $\gets \mathcal{B}$
\While{RemainingBudget $> 0$}
    \ForAll{nodes $v \notin \mathcal{S}$}
        \State Compute coverage score: number of $\mathcal{RR}$ sets containing $v$
        \State Compute normalized score: $\text{score} / \mathcal{C}(v)$
    \EndFor
    \State Select node $v^*$ with highest normalized score within budget
    \If{no such node exists}
        \State \textbf{break}
    \EndIf
    \State $\mathcal{S} \gets \mathcal{S} \cup \{v^*\}$,
           RemainingBudget $\gets$ RemainingBudget - $\mathcal{C}(v^*)$
    \State Mark RR sets covered by $v^*$
\EndWhile
\State \Return $\mathcal{S}$
\end{algorithmic}
\end{algorithm}
The \textsc{GreedySeedSelection} procedure (Algorithm~\ref{Algo:GreedySeedSelection}) selects a seed set under a budget constraint using precomputed $\mathcal{RR}$ sets. It starts with an empty seed set $\mathcal{S}$ and budget $\mathcal{B}$ (Line~1), then iteratively adds nodes while the budget remains (Line~2). In each round, all candidate nodes $v \notin \mathcal{S}$ are evaluated: their coverage score is the number of $\mathcal{RR}$ sets containing $v$ (Line~4), normalized by cost $\mathcal{C}(v)$ (Line~5). The node $v^{*}$ with the highest affordable normalized score is chosen (Line~7). If no node fits the budget, the loop terminates (Lines~8--10). Otherwise, $v^{*}$ is added to $\mathcal{S}$, its cost subtracted, and its covered $\mathcal{RR}$ sets marked (Lines~11--12) to avoid double counting. This process repeats until the budget is exhausted or no nodes remain, and the final seed set $\mathcal{S}$ is returned (Line~14).
\paragraph{Complexity Analysis of Algorithm~\ref{Algo:GreedySeedSelection}} In Algorithm~\ref{Algo:GreedySeedSelection}, initialization (Line~1) takes $\mathcal{O}(1)$ time. The main cost is the \texttt{while} loop (Lines~2--13), which may run up to $\mathcal{B}/\mathcal{C}_{\min}$ times, where $\mathcal{C}_{\min} = \min_{v \in \mathcal{V}} \mathcal{C}(v)$. In each iteration, computing coverage scores for all $n = |\mathcal{V}|$ nodes requires processing $N_{\mathcal{RR}}$ $\mathcal{RR}$ sets, giving $\mathcal{O}(n \cdot N_{\mathcal{RR}} \cdot |\mathcal{RR}(v)|)$. In the worst case $|\mathcal{RR}(v)| = n$, i.e., $\mathcal{O}(N_{\mathcal{RR}} \cdot n^2 )$. Normalized score computation (Line~5) and node selection (Line~7) add $\mathcal{O}(n)$ each, but are dominated as well. Marking covered $\mathcal{RR}$ sets (Line~12) takes $\mathcal{O}(N_{\mathcal{RR}} \cdot n)$. Hence, each iteration costs $\mathcal{O}(N_{\mathcal{RR}} \cdot n^2)$, and the overall time complexity is $\mathcal{O}\!\left(\tfrac{\mathcal{B}}{\mathcal{C}_{\min}} \cdot N_{\mathcal{RR}} \cdot n^2 \right)$. The space complexity is $\mathcal{O}(n + N_{\mathcal{RR}} \cdot n)$ = $\mathcal{O}(N_{\mathcal{RR}} \cdot n)$ (as $\mathcal{RR}$ sets dominate the overall cost), for maintaining node scores and marked $\mathcal{RR}$ sets. Hence, Theorem~\ref{Th:GreedySeedSelection} holds.
\begin{theorem}[Complexity of GreedySeedSelection] \label{Th:GreedySeedSelection}
The time and space complexity of Algorithm~\ref{Algo:GreedySeedSelection} are $\mathcal{O}\!\left(\tfrac{\mathcal{B}}{\mathcal{C}_{\min}} \cdot N_{\mathcal{RR}} \cdot n^2 \right)$ and $\mathcal{O}(N_{\mathcal{RR}} \cdot n)$, respectively.
\end{theorem}
\subsubsection{Part (iii): Computation of Motif-Oriented Profit}
\begin{algorithm}[!htbp]
\caption{ComputeMotifProfit}
\label{Algo:ComputeMotifProfit}
\begin{algorithmic}[1]
\Statex \textbf{Input:} Simulation results $\{A_i\}$, Motifs $\mathcal{M}$, Motif benefit $b_{\mathcal{M}}(\cdot)$, Threshold $\tau$, Seed cost $\mathcal{C}(\mathcal{S})$
\Statex \textbf{Output:} Average motif-oriented profit
\For{each simulation $A_i$}
    \State Identify $\mathcal{M}_i \gets \{m_j \in \mathcal{M} \mid |V(m_j) \cap A_i| \geq \tau\}$
    \State $F^{(i)}_{\mathcal{M}} \gets \sum_{m_j \in \mathcal{M}_i} b_{\mathcal{M}}(m_j)$
    \State $\Phi^{(i)}_{\mathcal{M}} \gets F^{(i)}_{\mathcal{M}} - \mathcal{C}(\mathcal{S})$
\EndFor
\State \Return $\dfrac{1}{R} \sum_i \Phi^{(i)}_{\mathcal{M}}$
\end{algorithmic}
\end{algorithm}
The \textsc{ComputeMotifProfit} procedure (Algorithm~\ref{Algo:ComputeMotifProfit}) concludes the RIS framework by computing the average motif-oriented profit from a given seed set using multiple diffusion simulations under the IC model. It takes as input the simulation results $\{A_i\}$, a motif set $\mathcal{M}$, motif-benefit function $b_{\mathcal{M}}(\cdot)$, threshold $\tau$, and seed cost $\mathcal{C}(\mathcal{S})$. For each simulation $A_i$, the active motifs $\mathcal{M}_i$ -- those with at least $\tau$ activated nodes -- are identified (Lines~1--2). The earned benefit $F^{(i)}_{\mathcal{M}}$ is the sum of the benefits of the active motifs (Line~3), and the net profit $\Phi^{(i)}_{\mathcal{M}}$ is $F^{(i)}_{\mathcal{M}} - \mathcal{C}(\mathcal{S})$ (Line~4). After $R$ simulations, the average profit $\tfrac{1}{R}\sum_i \Phi^{(i)}_{\mathcal{M}}$ is returned (Line~6), which estimates the motif-oriented earned profit $\Phi_{\mathcal{M}}(\mathcal{S})$ of Equation~\eqref{Eq:MotifProfit}. Since the motifs are vertex-disjoint, $\sum_{m_j \in \mathcal{M}_i} b_{\mathcal{M}}(m_j) = \sum_{v \in \bigcup \mathcal{M}_i} b(v)$, so this benefit may equivalently be accumulated over the nodes of the active motifs.
\paragraph{Complexity Analysis of Algorithm~\ref{Algo:ComputeMotifProfit}} The time complexity of Algorithm~\ref{Algo:ComputeMotifProfit} depends on the number $R$ of simulations, the number $|\mathcal{M}|$ of motifs, the maximum motif size $s_{\mathcal{M}} = \max_j |V(m_j)|$, and the number $n$ of nodes. In each simulation, checking threshold activation costs $\mathcal{O}(s_{\mathcal{M}})$ per motif, or $\mathcal{O}(|\mathcal{M}|\,s_{\mathcal{M}})$ in total. Computing the benefit $F^{(i)}_{\mathcal{M}}$ then requires at most $\mathcal{O}(|\mathcal{M}|)$ time. Hence, the per-simulation cost is $\mathcal{O}(|\mathcal{M}|\,s_{\mathcal{M}})$, and over $R$ simulations the total runtime is $\mathcal{O}\!\left(R\,|\mathcal{M}|\,s_{\mathcal{M}}\right)$. The space complexity is $\mathcal{O}(|\mathcal{M}|\,s_{\mathcal{M}} + n)$, for storing motif definitions and activated nodes. Hence, Theorem~\ref{Th:ComputeMotifProfit} holds.
\begin{theorem}[Complexity of ComputeMotifProfit] \label{Th:ComputeMotifProfit}
The time and space complexity of Algorithm~\ref{Algo:ComputeMotifProfit} are $\mathcal{O}(R\,|\mathcal{M}|\,s_{\mathcal{M}})$ and $\mathcal{O}(|\mathcal{M}|\,s_{\mathcal{M}} + n)$, respectively.
\end{theorem}
\paragraph{Complexity Analysis of Algorithm~\ref{Algo:RISMotif}} For one budget $\mathcal{B}$ and one threshold $\tau$, Algorithm~\ref{Algo:RISMotif} calls Algorithms~\ref{Algo:EstimateKPT}, \ref{Algo:GenerateRRsets}, \ref{Algo:GreedySeedSelection} and~\ref{Algo:ComputeMotifProfit} once each, and their time and space requirements are given by Theorems~\ref{Th:EstimateKPT}, \ref{Th:GenerateRRsets}, \ref{Th:GreedySeedSelection} and~\ref{Th:ComputeMotifProfit}. In addition, the $R$ Monte Carlo simulations of the diffusion from $\mathcal{S}$ (Line~7) take $\mathcal{O}(R\,(n+m))$ time, and the average benefit (Line~8) is computed in $\mathcal{O}(R \cdot n)$ time. The activated node sets $\{A_1, \ldots, A_R\}$ take $\mathcal{O}(R \cdot n)$ space. Hence, Theorem~\ref{Th:RISMotif} holds.
\begin{theorem}[Complexity of RISMotif] \label{Th:RISMotif}
For one budget and one threshold, the time and space complexity of Algorithm~\ref{Algo:RISMotif} are $\mathcal{O}\big((n+m)\log n + N_{\mathcal{RR}}\,(n+m) + \tfrac{\mathcal{B}}{\mathcal{C}_{\min}} \cdot N_{\mathcal{RR}} \cdot n^{2} + R\,(n+m) + R\,|\mathcal{M}|\,s_{\mathcal{M}}\big)$ and $\mathcal{O}(n+m+N_{\mathcal{RR}} \cdot n+|\mathcal{M}|\,s_{\mathcal{M}}+R \cdot n)$, respectively.
\end{theorem}
\subsection{RL4Motif: A Learning-Based Approach}
\label{Sec:RL4Motif}
\begin{figure}[!ht]
  \centering
  \includegraphics[width=\linewidth]{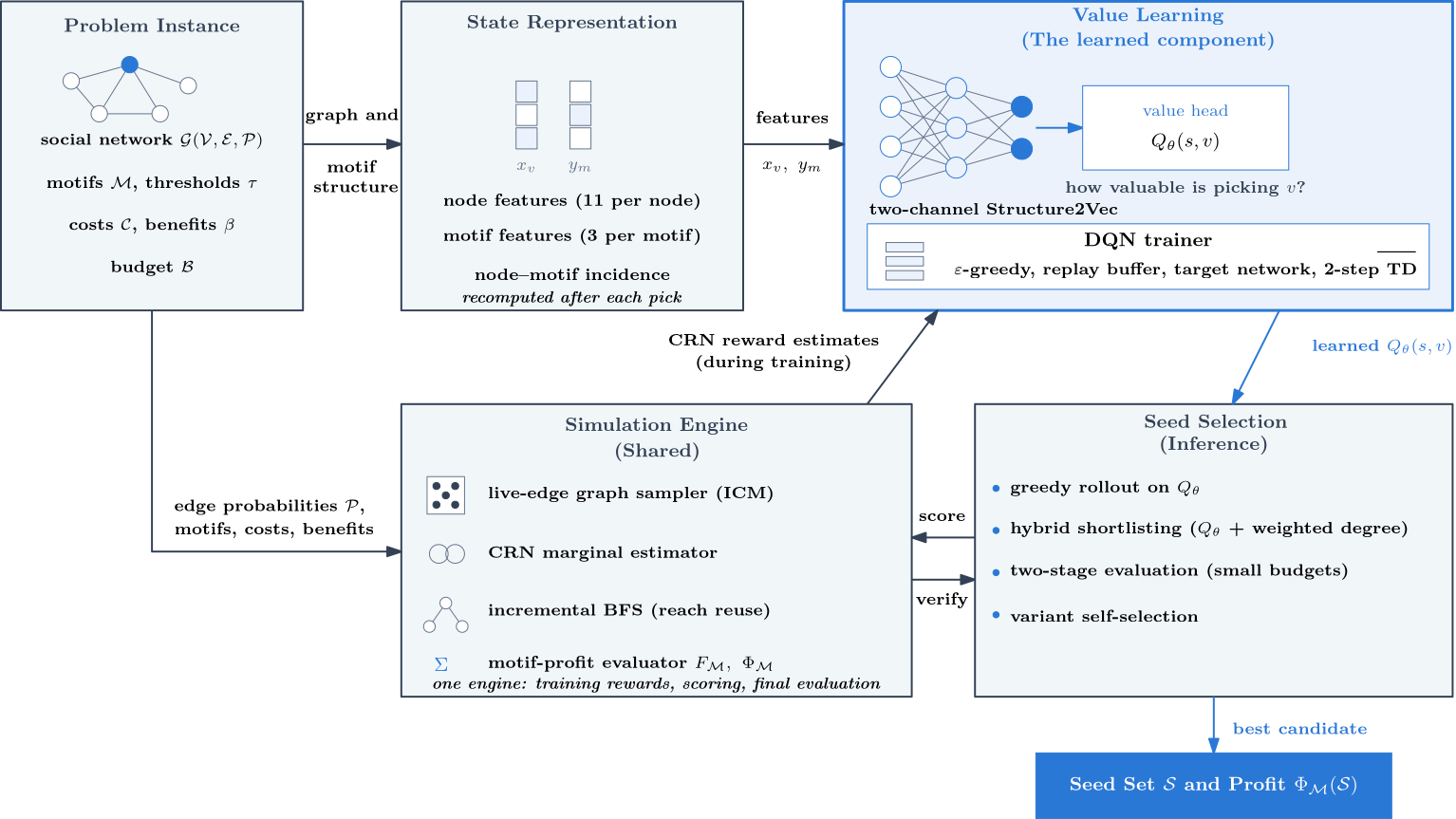}
  \caption{Block diagram of RL4Motif. The value network $Q_\theta(s,v)$ (two-channel Structure2Vec trained by DQN) is the only learned part, and a shared simulation engine supplies the training rewards, the candidate scores and the final evaluation.}
  \label{Fig:MotifRLDiagram}
\end{figure}

RL4Motif learns a seed-selection policy by deep reinforcement learning. Its central idea is that not only the state of the graph but also the state of the \emph{motifs} must drive the selection. The node is valuable when it can still push uncovered motifs over the activation threshold, which is distinct from being merely influential. The method has three parts, 1) a Markov decision process (MDP) that turns budgeted seed selection into a sequential decision problem (Section~\ref{Subsec:MDP}), 2) a two-channel graph neural network that embeds both the diffusion structure and the motif structure to estimate the value of each candidate node (Section~\ref{Subsec:S2V}), and 3) a hybrid inference procedure that combines the learned value function with low-variance Monte Carlo verification (Section~\ref{Subsec:Inference}). The conceptual view of this learning-based method is shown in Figure \ref{Fig:MotifRLDiagram}.

\subsubsection{MDP Formulation}
\label{Subsec:MDP}
We use the notation of Section~\ref{Sec:Problem}: the social network $\mathcal{G}(\mathcal{V},\mathcal{E},\mathcal{P})$, the vertex-disjoint motif set $\mathcal{M}=\{m_1,\dots,m_{|\mathcal{M}|}\}$ with motif benefit $b_{\mathcal{M}}(m_j)=\sum_{v\in V(m_j)}b(v)$ and threshold $\tau_j$, the cost function $\mathcal{C}$, the budget $\mathcal{B}$, and the activation indicator $I_{m_j}(\mathcal{S})$ of Equation~\eqref{Eq:Motif}.
The quantity to be learned from is the expected motif-oriented benefit of a seed set $\mathcal{S}$,
\begin{equation}
F_{\mathcal{M}}(\mathcal{S})\;=\;\mathbb{E}_{g\sim \mathrm{IC}}\Bigl[\;\sum_{m_j\in\mathcal{M}} I^{g}_{m_j}(\mathcal{S})\, b_{\mathcal{M}}(m_j)\Bigr],
\end{equation}
so that the objective of Definition~\ref{Def:Problem} is the motif-oriented profit $\Phi_{\mathcal{M}}(\mathcal{S})=F_{\mathcal{M}}(\mathcal{S})-\mathcal{C}(\mathcal{S})$ subject to $\mathcal{C}(\mathcal{S})\le \mathcal{B}$.
Seed selection is cast as an episodic MDP.
The \emph{state} $s_t$ at step $t$ is the triple $(\mathcal{G},\mathcal{M},\mathcal{S}_t)$ together with the remaining budget $\mathcal{B}'_t=\mathcal{B}-\mathcal{C}(\mathcal{S}_t)$.
An \emph{action} adds one affordable node $v$ that has not yet been selected. This node must satisfy the condition $\mathcal{C}(v)\le \mathcal{B}'_t$. The episode ends when no affordable node remains.
The \emph{reward} of adding $v$ is the marginal motif-oriented profit
\begin{equation}
r(\mathcal{S}_t,v)\;=\;\bigl[F_{\mathcal{M}}(\mathcal{S}_t\cup\{v\})-F_{\mathcal{M}}(\mathcal{S}_t)\bigr]-\mathcal{C}(v).
\label{Eq:Reward}
\end{equation}
Here, the term in brackets is the marginal motif-oriented benefit of $v$. We write it as $\Delta F_{\mathcal{M}}(v \mid \mathcal{S}_t)=F_{\mathcal{M}}(\mathcal{S}_t\cup\{v\})-F_{\mathcal{M}}(\mathcal{S}_t)$, and we write its estimate from sampled live graphs as $\Delta\hat{F}_{\mathcal{M}}(v \mid \mathcal{S}_t)$. The total reward collected over an episode equals $\Phi_{\mathcal{M}}(\mathcal{S})$ of the final seed set, so the reinforcement learning objective coincides with the motif-oriented profit objective. The marginal in Equation~\eqref{Eq:Reward} is estimated with \emph{common random numbers} (CRN). In each simulation, one live-edge graph is sampled by keeping each edge $(u_iu_j)$ with probability $\mathcal{P}(u_iu_j)$, and both $F_{\mathcal{M}}(\mathcal{S}_t)$ and $F_{\mathcal{M}}(\mathcal{S}_t\cup\{v\})$ are evaluated as deterministic reachability on that same live graph. Both terms of the difference share the same randomness, and this shared randomness cancels in the subtraction. Therefore, the marginal estimate has much lower variance than an estimate computed from two independent simulations. During training, $R_{rew}=32$ CRN simulations are used for each reward. This benefit is largest under the trivalency setting. In this setting, some edges have a high probability and others a very low one, so different simulations give very different outcomes. Because of this, estimates from independent simulations are very noisy, and sharing the randomness helps the most here.
\subsubsection{State Representation and the Two-Channel Structure2Vec Network}
\label{Subsec:S2V}
Each state is described by features on two kinds of objects, namely the nodes and the motifs.
Every \emph{node} $v$ carries an 11-dimensional feature vector.
The eleven features are
(1)~the normalised benefit $b(v)$;
(2)~the normalised cost $\mathcal{C}(v)$;
(3)~the out-degree of $v$;
(4)~the probability-weighted out-degree $\sum_{u}\mathcal{P}(vu)$, which separates a node with strong edges from a node with the same degree but weak edges;
(5)~the number of motifs that $v$ belongs to;
(6)~an indicator of whether $v$ is already in the seed set;
(7)~an indicator of whether $v$ is affordable under the remaining budget;
(8)~the current activation probability of $v$ under $\mathcal{S}_t$;
(9)~the number of still-uncovered motifs that $v$ belongs to;
(10)~the probability-weighted reach of $v$ into the members of still-uncovered motifs, accumulated over up to $H=4$ hops, where each extra hop is naturally discounted by the product of the edge probabilities;
(11)~the fraction of the budget remaining, which tells the network the decision horizon. Every \emph{motif} $m_j$ carries a 3-dimensional feature vector. The three features are
(1)~the normalised benefit $b_{\mathcal{M}}(m_j)$;
(2)~the closeness to the threshold, i.e., the expected number of activated members divided by $\tau_j$, clipped at 1; and
(3)~an indicator of whether the motif is already influenced.
The reach and closeness features are recomputed after every selection, so the network always sees which motifs are still open and which nodes can close them. The value of choosing node $v$ in state $s$ is denoted by $Q_\theta(s,v)$.
This value is produced by a two-channel Structure2Vec network \cite{pmlr-v48-daib16,3295222.3295382}. The network passes messages over the graph and between the nodes and the motifs at the same time. Let $x_v$ denote the feature vector of node $v$ and let $y_{m_j}$ denote the feature vector of motif $m_j$. Let $\mathbf{A}$ be the row-normalised probability-weighted adjacency matrix, where $\mathbf{A}_{vu}\propto\mathcal{P}(vu)$.
Every node $v$ has an embedding $\mu_v\in\mathbb{R}^{d_{emb}}$ and every motif $m_j$ has an embedding $\nu_{m_j}\in\mathbb{R}^{d_{emb}}$, with $d_{emb}=64$. All embeddings are initialised to zero. The embeddings are updated for $n_{mp}=3$ rounds as
\begin{align}
\nu_{m_j} &\leftarrow \mathrm{ReLU}\Bigl(\theta_A \operatorname*{mean}_{v\in V(m_j)}\mu_v \;+\; \theta_B\, y_{m_j}\Bigr),
\label{Eq:MotifEmbedding}\\
\mu_v &\leftarrow \mathrm{ReLU}\Bigl(\theta_1 x_v \;+\; \theta_2 \!\!\sum_{u:(vu)\in \mathcal{E}}\!\! \mathbf{A}_{vu}\,\mu_u \;+\; \theta_C \operatorname*{mean}_{m_j:\,v\in V(m_j)}\nu_{m_j}\Bigr),
\end{align}
where $m_j$ ranges over the motifs that contain $v$.
The term with $\theta_2$ carries information along the diffusion edges. We call it the \emph{graph channel}.
The terms with $\theta_A$ and $\theta_C$ exchange information between the nodes and the motifs that contain them. We call them the \emph{motif channel}.
After the last round, the network computes the score as
\begin{equation}
Q_\theta(s,v)\;=\;\theta_5\,\mathrm{ReLU}\Bigl(\bigl[\,\theta_6{\textstyle\sum_u}\mu_u \;\|\; \theta_7\,\mu_v \;\|\; \theta_8{\textstyle\sum_{j}}\nu_{m_j}\,\bigr]\Bigr),
\label{Eq:QValue}
\end{equation}
where $\|$ denotes concatenation.
The score combines three parts. The first part is a pool over all node embeddings. The second part is the embedding of the candidate node $v$ itself. The third part is a pool over all motif embeddings. Through the motif channel, $Q_\theta(s,v)$ reflects how many still-uncovered motifs the selection of $v$ would help complete, and not only how influential $v$ is in the graph.
\subsubsection{Training}
The network is trained as a Deep $Q$-Network \cite{3295222.3295382} (Algorithm~\ref{Algo:Train}).
The reward depends on the motif size and the threshold. Therefore, one agent is trained for each combination of dataset, probability setting, motif size $s_{\mathcal{M}}\in\{2,3,4\}$, and threshold $\tau\in\{1,\dots,s_{\mathcal{M}}\}$. Training is performed once at the largest budget of $\mathcal{B}=100$. The trained network is then reused without any change for inference at every budget. The training runs for $E_p=400$ episodes. In each episode, the agent builds one seed set with an $\varepsilon_e$-greedy policy. The value of $\varepsilon_e$ decays linearly from $1.0$ to $0.05$ over the first 150 episodes. Each transition is stored in a replay buffer of capacity $|\mathcal{H}|=5000$, together with its 2-step return.
After every episode, $U=4$ minibatches of $N_b=32$ transitions are sampled and the network is updated by Adam (learning rate $\eta=10^{-3}$) on the squared temporal-difference error
\begin{equation}
\Bigl(Q_\theta(s_t,v_t)-\bigl[r^{(2)}_t+\vartheta^{2}\max_{v'\ \mathrm{affordable}}Q_{\bar{\theta}}(s_{t+2},v')\bigr]\Bigr)^{2},
\label{Eq:TDError}
\end{equation}
with discount $\vartheta=0.99$, where $r^{(2)}_t$ is the 2-step discounted reward and $Q_{\bar{\theta}}$ is a target network synchronised every $K_{sync}=20$ updates.
Table~\ref{tab:hyper} lists all hyperparameters.
\begin{table}[t]
\centering
\caption{RL4Motif hyperparameters (identical for all datasets, probability settings, motif sizes, and thresholds).}
\label{tab:hyper}
\small
\begin{tabular}{l|l|l}
\toprule
Parameter & Symbol & Value \\
\midrule
Embedding dimension & $d_{emb}$ & 64 \\
Message-passing rounds & $n_{mp}$ & 3 \\
Reach-feature hops & $H$ & 4 \\
Training episodes & $E_p$ & 400 \\
Discount factor & $\vartheta$ & 0.99 \\
Multi-step return length & --- & 2 \\
Replay buffer capacity & $|\mathcal{H}|$ & 5000 \\
Minibatch size & $N_b$ & 32 \\
Gradient updates per episode & $U$ & 4 \\
Optimiser / learning rate & --- / $\eta$ & Adam / $10^{-3}$ \\
Exploration schedule & $\varepsilon_e$ & $1.0\to0.05$ over the first 150 episodes \\
Target-network synchronisation period & $K_{sync}$ & 20 updates \\
CRN simulations per reward & $R_{rew}$ & 32 \\
Training budget & $\mathcal{B}$ & 100 (reused at all budgets) \\
\midrule
Shortlist width (inference) & $w$ & 16 \\
CRN simulations per candidate (inference) & $R_{cand}$ & 64 \\
Small-budget threshold & $\mathcal{B}_0$ & 40 \\
Two-stage evaluation & $R_1$ / $n_s$ / $R_2$ & 8 / 64 / 128 \\
Variant-selection simulations & $R_{sel}$ & 2000 \\
Final-evaluation simulations & $R_{eval}$ & 10000 \\
\bottomrule
\end{tabular}
\end{table}

\begin{algorithm}[!ht]
\caption{RL4Motif: Value-Network Training}
\label{Algo:Train}
\begin{algorithmic}[1]
\Statex \textbf{Input:} Graph $\mathcal{G}(\mathcal{V},\mathcal{E},\mathcal{P})$, Cost function $\mathcal{C}(\cdot)$, Node-benefit function $b(\cdot)$, Motif set $\mathcal{M}$, Budget $\mathcal{B}$, Episodes $E_p$, CRN simulations per reward $R_{rew}$, Updates per episode $U$, Batch size $N_b$, Target period $K_{sync}$, Exploration schedule $\{\varepsilon_e\}$ (values in Table~\ref{tab:hyper})
\Statex \textbf{Output:} Trained value network $Q_\theta$
\State Initialize $Q_\theta$ by Equations~\eqref{Eq:MotifEmbedding} to \eqref{Eq:QValue}
\State Initialize target network $Q_{\bar{\theta}} \gets Q_\theta$ and replay buffer $\mathcal{H} \gets \emptyset$
\For{$i = 1$ to $E_p$}
    \State Initialize $\mathcal{S} \gets \emptyset$ and compute the state features (Section~\ref{Subsec:S2V})
    \While{an affordable node exists}
        \State Draw $z \sim \mathrm{Uniform}(0,1)$
        \If{$z < \varepsilon_e$}
            \State $v \gets$ a random affordable node
        \Else
            \State $v \gets \arg\max_{v'\,\text{affordable}} Q_\theta(s, v')$
        \EndIf
        \State $r(\mathcal{S}, v) \gets$ CRN estimate of Equation~\eqref{Eq:Reward} with $R_{rew}$ simulations
        \State $\mathcal{S} \gets \mathcal{S} \cup \{v\}$
        \State Update the activation probabilities and the state features
    \EndWhile
    \State Store the transitions of the episode in $\mathcal{H}$ with 2-step returns
    \For{$j = 1$ to $U$}
        \State Sample a minibatch of size $N_b$ from $\mathcal{H}$
        \State Perform one gradient step on the TD error of Equation~\eqref{Eq:TDError}
        \State After every $K_{sync}$ gradient steps, set $Q_{\bar{\theta}} \gets Q_\theta$
    \EndFor
\EndFor
\State \Return $Q_\theta$
\end{algorithmic}
\end{algorithm}

\subsubsection{Hybrid Inference}
\label{Subsec:Inference}
At inference time, the greedy rollout of $Q_\theta$ alone is fast. However, it can be misled where the learned value is uncertain. A full Monte Carlo greedy over all nodes is accurate but far too slow on large graphs. RL4Motif therefore selects each seed by a \emph{hybrid} rule (Algorithm~\ref{Algo:Inference}). The network proposes a shortlist, and a cheap low-variance simulation makes the final pick. At every step, the shortlist is the union of two sets. The first set contains the top-$w$ affordable nodes ranked by $Q_\theta$. The second set contains the top-$w$ affordable nodes ranked by probability-weighted out-degree. The degree part protects the selection against errors in the learned value function. Each shortlisted candidate is then scored by its estimated marginal motif value on $R_{cand}$ live-edge graphs. These $R_{cand}$ live graphs are \emph{shared across all candidates} of the step. Each live graph is sampled once, and the reach of the current seed set on it is computed once. Each candidate is then evaluated by an incremental breadth-first search. This search expands only the region that is newly reached from that candidate. Sharing the live graphs removes the dominant cost of one full simulation per candidate. It also lowers the variance of the comparison, because all candidates face the same randomness. The candidate with the largest average marginal profit \emph{per unit cost} is added to the seed set. The selection does not stop early when the best marginal is negative. The reason is that the objective is non-submodular for $\tau\ge2$. The first seed placed in a motif can have a marginal value near zero, while the second seed completes the motif and earns the benefit. An early stop would cut off such complementary pairs. For small budgets ($\mathcal{B}\le\mathcal{B}_0$), where each individual choice matters most, a \emph{two-stage evaluation} is also run. In the first stage, all affordable nodes are scored cheaply on $R_1=8$ shared live graphs. The $n_s=64$ best nodes by marginal profit per cost survive this stage. In the second stage, only these survivors are re-scored carefully on $R_2=128$ shared live graphs. This procedure matches the quality of scoring every node with hundreds of simulations at a small fraction of the cost. On the largest dataset (Wikivote), it reproduced the full-scan profit about $400\times$ faster. Finally, the method is self-selecting. For each budget, the plain rollout and the hybrid rule with $w=16$ and $R_{cand}=64$ each produce a candidate seed set.
For budgets $\mathcal{B}\le\mathcal{B}_0$, the hybrid rule with $2w=32$ and $2R_{cand}=128$ and the two-stage evaluation produce two more candidate seed sets.
Every candidate seed set is evaluated with $R_{sel}=2000$ Monte Carlo simulations, and the best one is kept. The reported motif profit of the kept seed set is then computed with $R_{eval}=10000$ independent Monte Carlo simulations. This is the same evaluation protocol used for every baseline, so all algorithms are compared like-for-like.

\begin{algorithm}[!htp]
\caption{RL4Motif: Hybrid Inference (one budget $\mathcal{B}$)}
\label{Algo:Inference}
\begin{algorithmic}[1]
\Statex \textbf{Input:} Trained value network $Q_\theta$, Graph $\mathcal{G}(\mathcal{V},\mathcal{E},\mathcal{P})$, Cost function $\mathcal{C}(\cdot)$, Node-benefit function $b(\cdot)$, Motif set $\mathcal{M}$, Budget $\mathcal{B}$, Shortlist width $w$, Per-candidate simulations $R_{cand}$, Two-stage parameters $(R_1,n_s,R_2)$, Small-budget threshold $\mathcal{B}_0$, Simulation counts $R_{sel}$ and $R_{eval}$ (values in Table~\ref{tab:hyper})
\Statex \textbf{Output:} Seed set $\mathcal{S}$ and its estimated motif-oriented profit
\State Initialize the variant list $\mathbb{V} \gets \{\textsc{Rollout},\ \textsc{Hybrid}(w,R_{cand})\}$
\If{$\mathcal{B} \le \mathcal{B}_0$}
    \State $\mathbb{V} \gets \mathbb{V} \cup \{\textsc{Hybrid}(2w,2R_{cand}),\ \textsc{TwoStage}(R_1,n_s,R_2)\}$
\EndIf
\For{$j = 1$ to $|\mathbb{V}|$}
    \State $\mathcal{S}_j \gets$ the seed set returned by the $j$-th variant in $\mathbb{V}$
\EndFor
\State Select $\mathcal{S} \gets \arg\max_{\mathcal{S}_j} \widehat{\Phi}_{\mathcal{M}}(\mathcal{S}_j)$, estimated with $R_{sel}$ Monte Carlo simulations
\State \Return $\mathcal{S}$ and $\widehat{\Phi}_{\mathcal{M}}(\mathcal{S})$, estimated with $R_{eval}$ Monte Carlo simulations
\Statex
\Procedure{Hybrid}{$w$, $R_{cand}$}
    \State Initialize $\mathcal{S} \gets \emptyset$
    \While{an affordable node exists}
        \State $\mathcal{W}_Q \gets$ the top-$w$ affordable nodes by $Q_\theta(s,\cdot)$
        \State $\mathcal{W}_D \gets$ the top-$w$ affordable nodes by probability-weighted out-degree
        \State $\mathcal{W} \gets \mathcal{W}_Q \cup \mathcal{W}_D$
        \State Sample $R_{cand}$ shared live-edge graphs and compute the reach of $\mathcal{S}$ on each once
        \For{each node $v \in \mathcal{W}$}
            \State $\Delta\hat{F}_{\mathcal{M}}(v \mid \mathcal{S}) \gets$ average marginal motif value of $v$ over the $R_{cand}$ graphs, by incremental BFS
        \EndFor
        \State Select $v^{*} \gets \arg\max_{v \in \mathcal{W}} \bigl(\Delta\hat{F}_{\mathcal{M}}(v \mid \mathcal{S})-\mathcal{C}(v)\bigr)/\mathcal{C}(v)$
        \State $\mathcal{S} \gets \mathcal{S} \cup \{v^{*}\}$
    \EndWhile
    \State \Return $\mathcal{S}$
\EndProcedure
\Statex
\Procedure{TwoStage}{$R_1$, $n_s$, $R_2$}
    \State Initialize $\mathcal{S} \gets \emptyset$
    \While{an affordable node exists}
        \State $\Delta_1\hat{F}_{\mathcal{M}}(v \mid \mathcal{S}) \gets$ marginal motif value of every affordable node $v$ on $R_1$ shared live-edge graphs
        \State $\mathcal{W}_{n_s} \gets$ the $n_s$ nodes with the largest $\bigl(\Delta_1\hat{F}_{\mathcal{M}}(v \mid \mathcal{S})-\mathcal{C}(v)\bigr)/\mathcal{C}(v)$
        \State $\Delta_2\hat{F}_{\mathcal{M}}(v \mid \mathcal{S}) \gets$ marginal motif value of every node $v \in \mathcal{W}_{n_s}$ on $R_2$ shared live-edge graphs
        \State Select $v^{*} \gets \arg\max_{v \in \mathcal{W}_{n_s}} \bigl(\Delta_2\hat{F}_{\mathcal{M}}(v \mid \mathcal{S})-\mathcal{C}(v)\bigr)/\mathcal{C}(v)$
        \State $\mathcal{S} \gets \mathcal{S} \cup \{v^{*}\}$
    \EndWhile
    \State \Return $\mathcal{S}$
\EndProcedure
\end{algorithmic}
\end{algorithm}

\subsubsection{Complexity Analysis}
In this subsection, we analyze Algorithms~\ref{Algo:Train} and~\ref{Algo:Inference}. We treat the embedding dimension $d_{emb}$, the number of message-passing rounds $n_{mp}$ and the number of reach-feature hops $H$ as constants, and we write $k_{\max} = \lfloor \mathcal{B}/\mathcal{C}_{\min} \rfloor$ for the largest number of seed nodes that the budget allows. One forward pass of the two-channel Structure2Vec network (Equations~\eqref{Eq:MotifEmbedding} to~\eqref{Eq:QValue}) passes messages along the edges of the graph and between the nodes and their motifs, so it takes $\mathcal{O}(n+m+|\mathcal{M}|\,s_{\mathcal{M}})$ time. The recomputation of the state features and one simulation on a sampled live-edge graph, together with the evaluation of the motifs on it, take $\mathcal{O}(n+m+|\mathcal{M}|\,s_{\mathcal{M}})$ time as well.

\paragraph{Complexity Analysis of Algorithm~\ref{Algo:Train}} Training is a one-time cost for each combination of probability setting, motif size, and threshold. Each of the $E_p$ episodes costs one $\varepsilon_e$-greedy rollout plus $U$ minibatch updates. A rollout selects at most $k_{\max}$ seed nodes. For each of them, the network is evaluated once to choose the node, the reward is estimated with $R_{rew}$ CRN simulations, and the state features are updated, which takes $\mathcal{O}(R_{rew}\,(n+m+|\mathcal{M}|\,s_{\mathcal{M}}))$ time. Each of the $U$ updates performs a forward and a backward pass for the $N_b$ transitions of a minibatch, which takes $\mathcal{O}(N_b\,(n+m+|\mathcal{M}|\,s_{\mathcal{M}}))$ time. The space is needed for the graph, the motifs, the embeddings of the nodes and of the motifs, and the replay buffer. We assume that a transition is stored as its seed set and its selected node, from which its state is rebuilt when it is sampled, so the replay buffer takes $\mathcal{O}(|\mathcal{H}| \cdot k_{\max})$ space. Hence, Theorem~\ref{Th:Train} holds.
\begin{theorem}[Complexity of RL4Motif Training] \label{Th:Train}
The time and space complexity of Algorithm~\ref{Algo:Train} are $\mathcal{O}\big(E_p\,(k_{\max}\,R_{rew} + U\,N_b)\,(n+m+|\mathcal{M}|\,s_{\mathcal{M}})\big)$ and $\mathcal{O}(n+m+|\mathcal{M}|\,s_{\mathcal{M}} + |\mathcal{H}| \cdot k_{\max})$, respectively.
\end{theorem}

\paragraph{Complexity Analysis of Algorithm~\ref{Algo:Inference}} The trained network is reused at all ten budgets without retraining. Every variant in $\mathbb{V}$ selects at most $k_{\max}$ seed nodes. The rollout evaluates the network once for every selection. Consider the cost of one hybrid step. It samples $R_{cand}$ live-edge graphs and computes the reach of the current seed set on each of them once. It then runs $\mathcal{O}(|\mathcal{W}|\cdot R_{cand})$ incremental searches, where $\mathcal{W}$ is the shortlist, with $|\mathcal{W}|\le 2w$. Each incremental search explores only the region that is newly reached from one candidate, and in the worst case it takes $\mathcal{O}(n+m+|\mathcal{M}|\,s_{\mathcal{M}})$ time. A naive Monte Carlo greedy would instead need $\mathcal{O}(n\cdot R_{cand})$ full simulations at every step. Hence, one hybrid step takes $\mathcal{O}(w\,R_{cand}\,(n+m+|\mathcal{M}|\,s_{\mathcal{M}}))$ time. The two-stage evaluation is also cheap by design. Its exhaustive first stage uses only $R_1$ samples per node, with $R_1\ll R_2$. Its expensive second stage, with $R_2$ samples, touches at most $n_s$ surviving nodes, so one two-stage step takes $\mathcal{O}((n\,R_1 + n_s\,R_2)\,(n+m+|\mathcal{M}|\,s_{\mathcal{M}}))$ time. The selection among the candidate seed sets and the final evaluation take $\mathcal{O}((R_{sel}+R_{eval})\,(n+m+|\mathcal{M}|\,s_{\mathcal{M}}))$ time. The space is needed for the graph, the motifs, the embeddings, and the sampled live-edge graphs with their reach sets, of which at most $\max(R_{cand}, R_2)$ are kept at the same time. Two devices are responsible for the efficiency of the inference. The first device is the sharing of live-edge graphs combined with incremental search. The second device is the two-stage candidate evaluation. Together they reduce the inference time per configuration on the largest dataset from hours to about a minute, and they do so without changing the selected profit. Hence, Theorem~\ref{Th:Inference} holds.
\begin{theorem}[Complexity of RL4Motif Inference] \label{Th:Inference}
For one budget $\mathcal{B}$, the time and space complexity of Algorithm~\ref{Algo:Inference} are $\mathcal{O}\big((k_{\max}\,(w\,R_{cand} + n\,R_1 + n_s\,R_2) + R_{sel} + R_{eval})\,(n+m+|\mathcal{M}|\,s_{\mathcal{M}})\big)$ and $\mathcal{O}\big(\max(R_{cand}, R_2)\,(n+m) + |\mathcal{M}|\,s_{\mathcal{M}}\big)$, respectively. For $\mathcal{B} > \mathcal{B}_0$, the term $n\,R_1 + n_s\,R_2$ is absent.
\end{theorem}
\section{Experimental Evaluation} \label{Sec:Experiments}
We next present the experimental evaluation of the proposed approaches, beginning with the datasets.
\subsection{Dataset Description}
We use the following four datasets in the experiments of this paper.
\begin{itemize}
    \item \textbf{Congress-Twitter (Congress)}~\cite{fink2023centrality,fink2023twitter}: This network represents the Twitter interactions among the members of the 117th United States Congress, both the House of Representatives and the Senate. The data were collected with the Twitter API. An edge between two members is weighted by the fraction of times one member retweeted, quote tweeted, replied to or mentioned a tweet of the other member.
    \item \textbf{Email-Eu-Core}~\cite{yin2017local,leskovec2007graph}: This network was built from the email data of a large European research institution. A node represents a member of the institution, and a directed edge $(u,v)$ means that the member $u$ sent at least one email to the member $v$. Only the emails exchanged between the members of the institution are included.
    \item \textbf{Facebook}~\cite{leskovec2012learning}: This dataset consists of the friend lists (circles) of Facebook users, collected from survey participants with a Facebook app. A node represents a user, and an edge joins two users who are friends. The dataset also contains node features (profiles), which are not used in this paper.
    \item \textbf{Wiki-Vote (Wikivote)}~\cite{leskovec2010signed,leskovec2010predicting}: This network contains the Wikipedia voting data from the inception of Wikipedia until January 2008. A node represents a Wikipedia user, and a directed edge $(u,v)$ means that the user $u$ voted on the user $v$.
\end{itemize}
Table~\ref{Tab:Datasets} gives the basic statistics of the datasets: the number of nodes $n$, the number of edges $m$, the maximum degree $d_{max}$ and the average degree $d_{avg}$. The degree of a node is the sum of its in-degree and its out-degree, and for an undirected dataset it is the number of neighbors of the node. The datasets are available from the Stanford Large Network Dataset Collection (\url{https://snap.stanford.edu/data/}).

\begin{table}[!htbp]
\centering
\caption{Basic statistics of the datasets}
\label{Tab:Datasets}
\small
\renewcommand{\arraystretch}{1.15}
\begin{tabularx}{\textwidth}{|l|*{5}{>{\centering\arraybackslash}X|}}
\hline
\textbf{Dataset} & \textbf{Type} & $n$ & $m$ & $d_{max}$ & $d_{avg}$ \\
\hline
Congress-Twitter & Directed & 475 & 13289 & 284 & 55.95 \\
\hline
Email-Eu-Core & Directed & 1005 & 25571 & 546 & 50.89 \\
\hline
Facebook & Undirected & 4039 & 88234 & 1045 & 43.69 \\
\hline
Wiki-Vote & Directed & 7115 & 103689 & 1167 & 29.15 \\
\hline
\end{tabularx}
\end{table}
\subsection{Experimental Setup}
In this paper, several parameters need to be defined, beginning with the influence probability setting.
\paragraph{Influence Probability} We consider the following three influence probability settings.
\begin{itemize}
    \item \textbf{Trivalency}: Each edge is assigned a probability chosen uniformly at random from $\{0.1, 0.01, 0.001\}$.
    \item \textbf{Uniform}: Each edge is assigned the same influence probability, $\mathcal{P}(u_iu_j)=0.1$.
    \item \textbf{Weighted Cascade}: Each edge $(u_iu_j)$ is assigned the probability $1/d_{in}(u_j)$, where $d_{in}(u_j)$ is the in-degree of the target node $u_j$.
\end{itemize}
\paragraph{Cost and Benefit Values} We use a degree-proportional cost setting, where a higher out-degree implies a higher cost, as in practice (e.g., celebrities with more followers demand higher fees). The benefit $b(v)$ of each node is then assigned by scaling its cost by a node-specific factor.
 The benefit of a motif is the sum of its members' node benefits, $b_{\mathcal{M}}(m_j) = \sum_{v \in V(m_j)} b(v)$, and the motif set is chosen to be vertex-disjoint.
\paragraph{Environment Setup} All algorithms were implemented in Python~3.13.5 with NetworkX~3.5, and experiments were run on a Linux desktop with 64 GB RAM and a 32-core Intel i9 processor. The implementation of the proposed and the baseline methods is available at \url{https://github.com/PoonamSharma-PY/MotifProfitJournal.git}.
\subsection{Methods Compared}
We compare our two proposed methods, RL4Motif (Section \ref{Sec:RL4Motif}) and RISMotif (Section \ref{Sec:RISMotif}), against the following baselines:
\begin{itemize}
    \item \textbf{Random}: Nodes are selected randomly until the budget is exhausted, as in Kempe et al.~\cite{kempe2003maximizing}.
    \item \textbf{High Degree}: Nodes are ranked by degree and selected in order until the budget is exhausted. This baseline is used, for example, by Kempe et al.~\cite{kempe2003maximizing}.
    \item \textbf{CELF}: A popular influence maximization algorithm by Leskovec et al. \cite{DBLP:conf/kdd/LeskovecKGFVG07}, adapted here for profit maximization.
    \item \textbf{Greedy}: Starting with an empty set, nodes are added iteratively based on marginal profit gain \cite{kempe2003maximizing}.
\end{itemize}
\subsection{Research Questions}
The experiments answer the following research questions (RQ).
\begin{itemize}
\item \textbf{RQ1 (Impact of the Budget):} How does motif profit respond to increasing seed budget, and how efficiently does each algorithm convert budget into profit?
\item \textbf{RQ2 (Impact of the Threshold):} How does the motif activation threshold $\tau$ affect attainable profit, and does the advantage of motif-awareness grow as the threshold tightens?
\item \textbf{RQ3 (Impact of the Motif Size):} How does motif size influence profit at a fixed threshold?
\item \textbf{RQ4 (Learning Versus Non-Learning):} Does the learning-based RL4Motif earn higher motif profit than the non-learning-based algorithms (RISMotif, CELF, Greedy, High Degree, Random) across datasets, probability settings, budgets, motif sizes, and activation thresholds?
\item \textbf{RQ5 (Execution Time):} How does the execution time of the proposed methods compare with that of the baselines, and how does it scale as the budget increases?
\end{itemize}
\subsection{Experimental Results and Discussion}
\subsubsection{RQ1: Impact of the Budget}

\begin{figure}[t]
    \centering
    \includegraphics[width=1.0\textwidth]{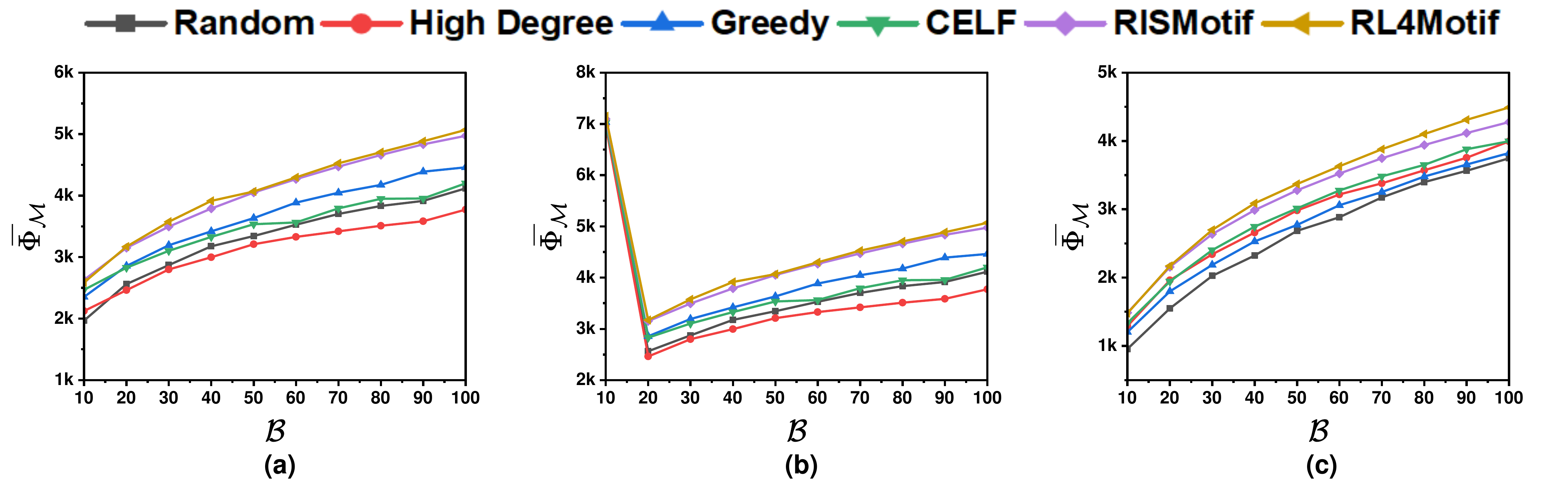}
    \caption{Average motif profit $\overline{\Phi}_{\mathcal{M}}$ versus budget $\mathcal{B}$ (\textit{Congress}): (a) trivalency, (b) uniform, (c) weighted cascade}
    \label{Fig:CongressMeanProfit}
\end{figure}

\begin{figure}[t]
    \centering
    \includegraphics[width=1.0\textwidth]{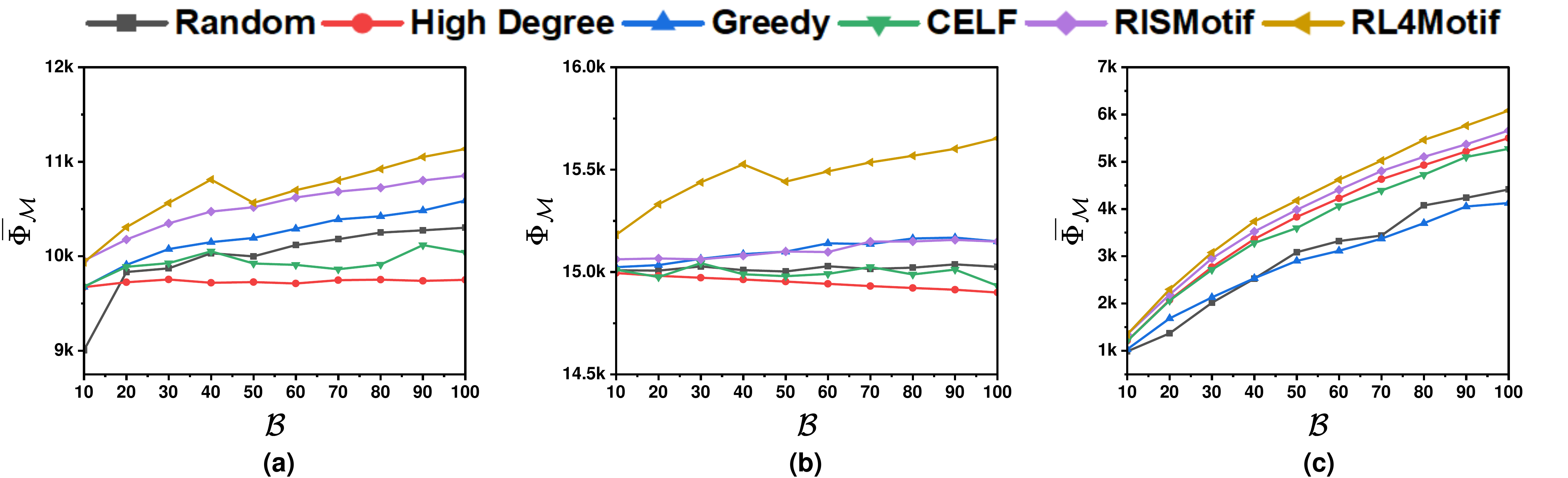}
    \caption{Average motif profit $\overline{\Phi}_{\mathcal{M}}$ versus budget $\mathcal{B}$ (\textit{Email-Eu-Core}): (a) trivalency, (b) uniform, (c) weighted cascade}
    \label{Fig:EuemailMeanProfit}
\end{figure}

\begin{figure}[t]
    \centering
    \includegraphics[width=1.0\textwidth]{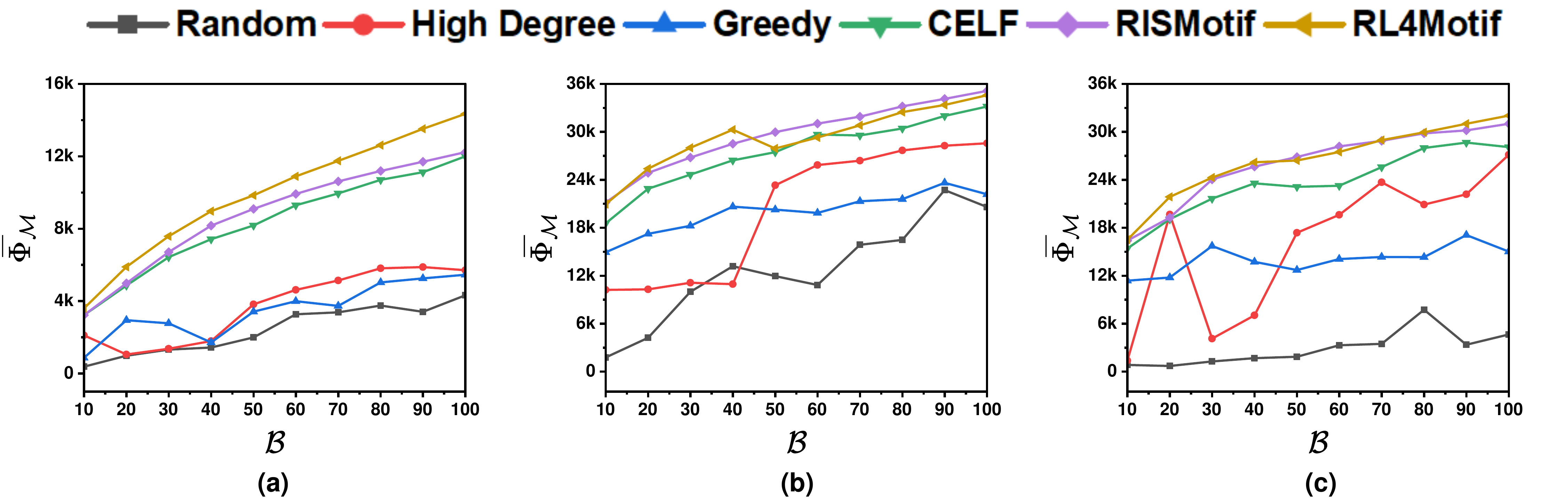}
    \caption{Average motif profit $\overline{\Phi}_{\mathcal{M}}$ versus budget $\mathcal{B}$ (\textit{Facebook}): (a) trivalency, (b) uniform, (c) weighted cascade}
    \label{Fig:FacebookMeanProfit}
\end{figure}

\begin{figure}[t]
    \centering
    \includegraphics[width=1.0\textwidth]{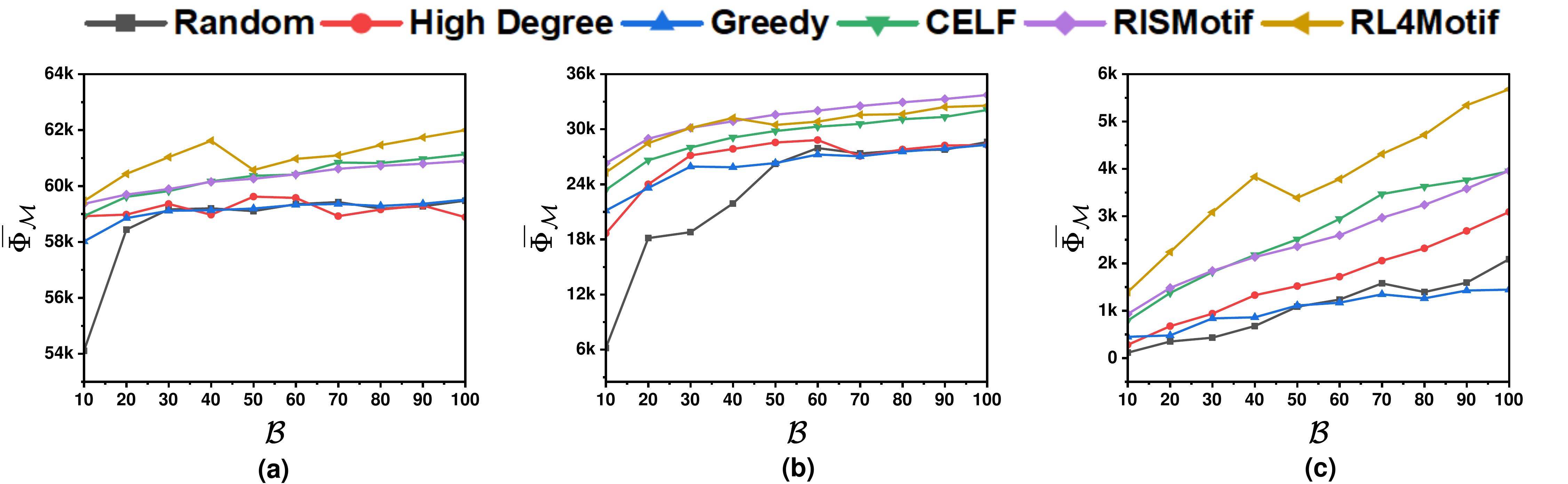}
    \caption{Average motif profit $\overline{\Phi}_{\mathcal{M}}$ versus budget $\mathcal{B}$ (\textit{Wikivote}): (a) trivalency, (b) uniform, (c) weighted cascade}
    \label{Fig:WikivoteMeanProfit}
\end{figure}

Figures \ref{Fig:CongressMeanProfit} to \ref{Fig:WikivoteMeanProfit} show the impact of an increasing budget on the profit earned under three probability settings. These settings are trivalency, uniform, and weighted cascade. The overall pattern is that the average motif profit increases with the budget across all probability settings. Each probability setting also has its own strength. On the Congress dataset, we raise the budget from $10$ to $100$. The average motif profit of RL4Motif then rises from $2586$ to $5069$ under the trivalency setting, which is an increase of $1.96$ times (Figure~\ref{Fig:CongressMeanProfit}(a)). Under the weighted cascade setting it rises from $1478$ to $4490$, which is $3.04$ times (Figure~\ref{Fig:CongressMeanProfit}(c)). Under the uniform setting it rises from $7149$ to $7767$, which is $1.09$ times (Figure~\ref{Fig:CongressMeanProfit}(b)). The same pattern holds on the Email-Eu-Core dataset (Figure~\ref{Fig:EuemailMeanProfit}). The increases there are $1.12$ times under trivalency, $4.51$ times under weighted cascade, and $1.03$ times under uniform. On the Wikivote dataset, the increases are $1.29$ times, $4.08$ times, and $1.04$ times in the same order (Figure~\ref{Fig:WikivoteMeanProfit}). The Facebook dataset responds most strongly overall (Figure~\ref{Fig:FacebookMeanProfit}). Its increases are $3.99$ times under trivalency, $1.94$ times under weighted cascade, and $1.65$ times under uniform.

The uniform setting saturates early. Under this setting, even a small budget reaches most of the network. Extra budget, therefore, buys little. Under the trivalency and weighted cascade settings, influence spreads weakly. Additional seeds keep opening new motifs there.

The returns are diminishing everywhere. The average motif profit gained per additional $10$ units of budget falls between the low budgets ($10$ to $40$) and the high budgets ($80$ to $100$). This holds on every dataset and probability setting. For RL4Motif the marginal gain falls from $443$ to $181$ on Congress under trivalency (Figure~\ref{Fig:CongressMeanProfit}(a)). It falls from $797$ to $353$ on Email-Eu-Core under weighted cascade (Figure~\ref{Fig:EuemailMeanProfit}(c)). It falls from $3109$ to $1254$ on Facebook under uniform (Figure~\ref{Fig:FacebookMeanProfit}(b)). It falls from $1979$ to $334$ on Wikivote under trivalency (Figure~\ref{Fig:WikivoteMeanProfit}(a)). Budget efficiency drops in the same way as the budget goes from $10$ to $100$. On Congress under trivalency each unit of budget returns $259$ profit at budget $10$ but only $51$ at budget $100$. This is $5.1$ times less. Across all twelve dataset and probability setting pairs this drop ranges from $2.2$ times on Email-Eu-Core under weighted cascade to $9.7$ times on Email-Eu-Core under uniform.

RL4Motif converts budget into profit better than RISMotif over most of the budget range. On the Congress dataset it is ahead of RISMotif at nine of the ten budgets under trivalency (Figure~\ref{Fig:CongressMeanProfit}(a)). Its largest lead there is $+3.3\%$ at budget $40$. It is ahead at all ten budgets under uniform (Figure~\ref{Fig:CongressMeanProfit}(b)). Its lead under weighted cascade grows steadily and reaches $+5.0\%$ at budget $100$, with $4490$ for RL4Motif against $4277$ for RISMotif (Figure~\ref{Fig:CongressMeanProfit}(c)). On the Euemail dataset it leads at $29$ of the $30$ setting and budget combinations (Figure~\ref{Fig:EuemailMeanProfit}). At budget $100$ it reaches $+3.3\%$ under uniform and $+7.4\%$ under weighted cascade, with $6084$ for RL4Motif against $5662$ for RISMotif. On the Facebook dataset under trivalency RL4Motif leads at every budget (Figure~\ref{Fig:FacebookMeanProfit}(a)). The lead is $+11.5\%$ at budget $10$ and $+17.2\%$ at budget $100$, with $14343$ against $12233$. The peak lead is $+18.1\%$ at budget $20$. On the Wikivote dataset under weighted cascade the lead is the largest of all (Figure~\ref{Fig:WikivoteMeanProfit}(c)). It is $+49.4\%$ at budget $10$ and $+43.4\%$ at budget $100$, with $5678$ against $3960$. It peaks at $+79.5\%$ at budget $40$.

Overall, RL4Motif earns the highest profit at $100$ of the $120$ instances. RISMotif takes the remaining $20$. No other baseline wins at any point. The margins by which RISMotif leads are small. On Wikivote under trivalency it is ahead at eight of the ten budgets and by at most $3.9\%$ (Figure~\ref{Fig:WikivoteMeanProfit}(a)). On Facebook under uniform it is ahead at seven of the ten budgets and by at most $6.8\%$ at budget $50$ (Figure~\ref{Fig:FacebookMeanProfit}(b)). Both gaps are small next to the leads of RL4Motif elsewhere.

\subsubsection{RQ2: Impact of the Threshold}
\begin{figure}[!ht]
  \centering
  \includegraphics[width=1.0\textwidth]{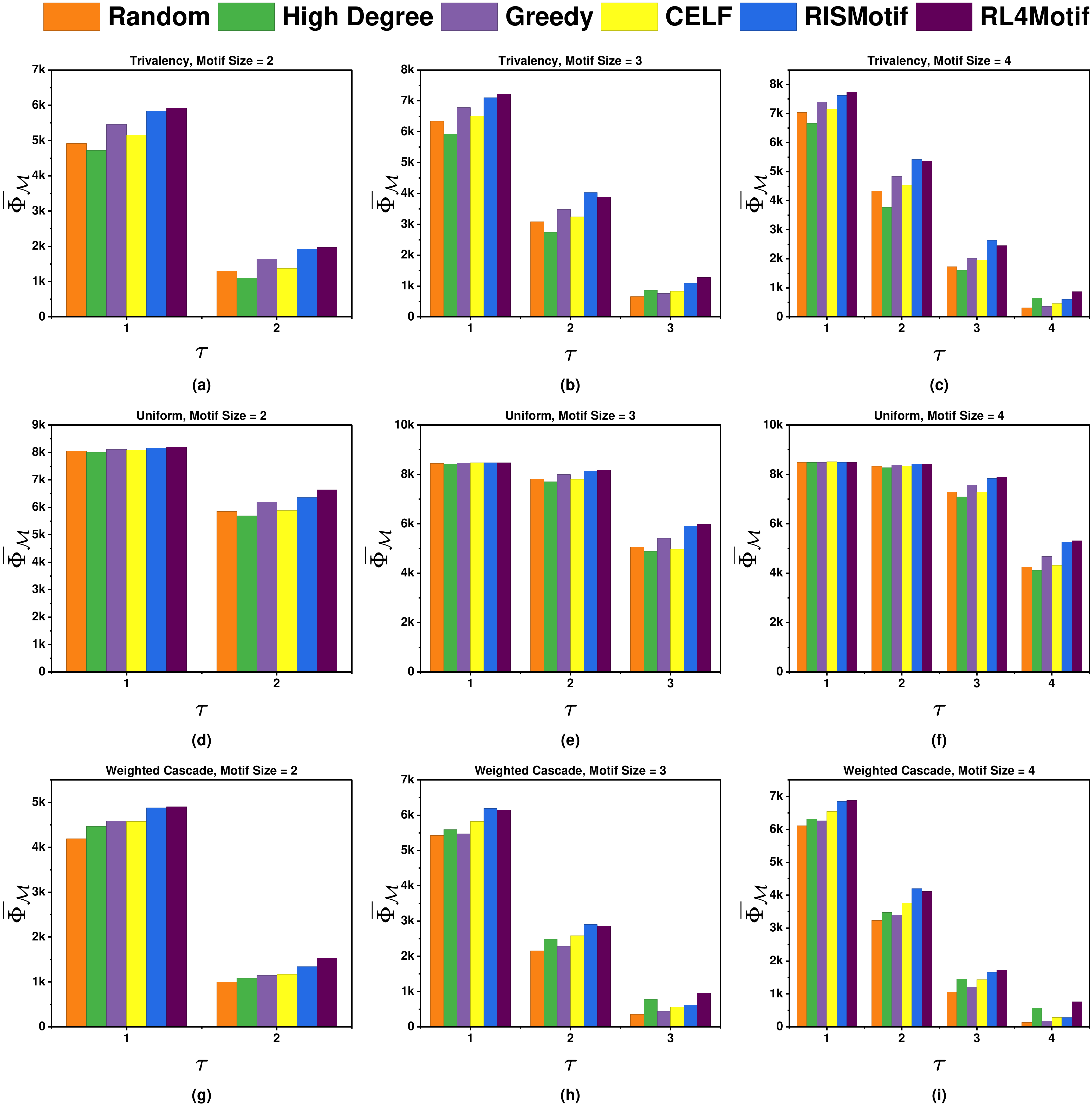}
  \caption{Average motif profit $\overline{\Phi}_{\mathcal{M}}$ versus motif threshold $\tau$ for all motif sizes (\textit{Congress})}
  \label{Fig:MotifThresholdCongress}
\end{figure}

\begin{figure}[!ht]
  \centering
  \includegraphics[width=1.0\textwidth]{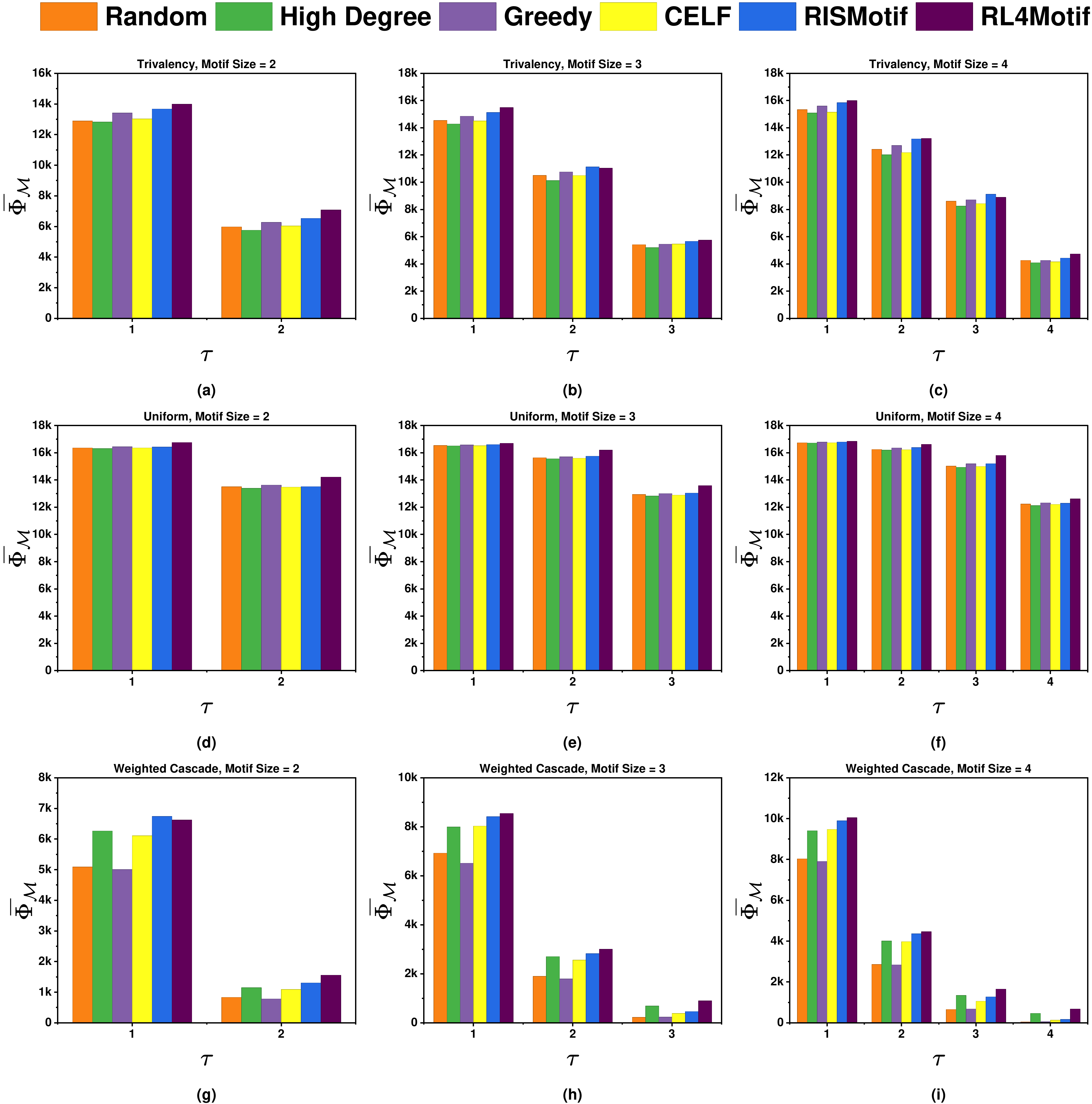}
  \caption{Average motif profit $\overline{\Phi}_{\mathcal{M}}$ versus motif threshold $\tau$ for all motif sizes (\textit{Email-Eu-Core})}
  \label{Fig:MotifThresholdEuemail}
\end{figure}

In Figures \ref{Fig:MotifThresholdCongress} to \ref{Fig:MotifThresholdWikivote}, we show the profit earned at various thresholds for each motif size.
\\ \textbf{Trivalency.}
For size-4 motifs, the profit of RL4Motif decreases sharply as the threshold increases. On the Congress dataset it falls from $7740$ at $\tau=1$ to $869$ at $\tau=4$, which is an $8.9$ times reduction (Figure~\ref{Fig:MotifThresholdCongress}(a) to (c)). Similar declines are observed on the other datasets. On Email-Eu-Core it falls from $15989$ to $4725$, which is $3.4$ times (Figure~\ref{Fig:MotifThresholdEuemail}(a) to (c)). On Facebook it falls from $23067$ to $1887$, which is $12.2$ times (Figure~\ref{Fig:MotifThresholdFacebook}(a) to (c)). On Wikivote it falls from $79435$ to $958$, which is $82.9$ times (Figure~\ref{Fig:MotifThresholdWikivote}(a) to (c)). The advantage of RL4Motif over RISMotif also increases with the threshold. The profits of the two methods are comparable at $\tau=1$. At $\tau=4$, RL4Motif earns $42.5\%$, $6.8\%$, $214.9\%$, and $158.3\%$ higher profit on Congress, Euemail, Facebook, and Wikivote, respectively.
\\ \textbf{Uniform.}
Under the uniform setting, the profit declines more gradually as the motif threshold increases. For size-4 motifs, the reduction is $1.6$ times on Congress, from $8493$ to $5318$ (Figure~\ref{Fig:MotifThresholdCongress}(d) to (f)). It is $1.3$ times on Email-Eu-Core (Figure~\ref{Fig:MotifThresholdEuemail}(d) to (f)). In comparison, it is $5.0$ times on Facebook (Figure~\ref{Fig:MotifThresholdFacebook}(d) to (f)) and $15.6$ times on Wikivote (Figure~\ref{Fig:MotifThresholdWikivote}(d) to (f)). The advantage of RL4Motif over RISMotif again increases as the threshold increases. At $\tau=4$, RL4Motif earns $1.0\%$ more on Congress, $2.7\%$ more on Euemail, $27.4\%$ more on Facebook, and $41.0\%$ more on Wikivote. Motif-aware reinforcement learning, therefore, becomes more beneficial when higher motif thresholds are more difficult to satisfy.
\\ \textbf{Weighted cascade.}
The weighted cascade setting shows a much sharper reduction in profit. For size-4 motifs, the profit decreases by $9.0$ times on Congress, from $6881$ to $762$ (Figure~\ref{Fig:MotifThresholdCongress}). It decreases by $14.8$ times on Email-Eu-Core, from $10044$ to $677$ (Figure~\ref{Fig:MotifThresholdEuemail}). It decreases by $11.4$ times on Facebook, from $50399$ to $4429$ (Figure~\ref{Fig:MotifThresholdFacebook}). This setting also gives the largest gains to RL4Motif. At $\tau=4$, RL4Motif earns $169.3\%$ more than RISMotif on Congress and $318.0\%$ more on Euemail. On Wikivote, it leads RISMotif by margins between $12\%$ and $380\%$ for $\tau\leq 3$ (Figure~\ref{Fig:MotifThresholdWikivote}). At higher thresholds on Wikivote, the reachable motif benefit becomes too small to offset the seed cost. The profit of every algorithm then approaches zero.

Overall, increasing the motif threshold reduces the profit in every fixed-size series. The advantage of RL4Motif generally becomes stronger at the same time. At the highest threshold of each of the $36$ fixed-size series, RL4Motif outperforms RISMotif.

\subsubsection{RQ3: Impact of the Motif Size}
\begin{figure}[!ht]
  \centering
  \includegraphics[width=1.0\textwidth]{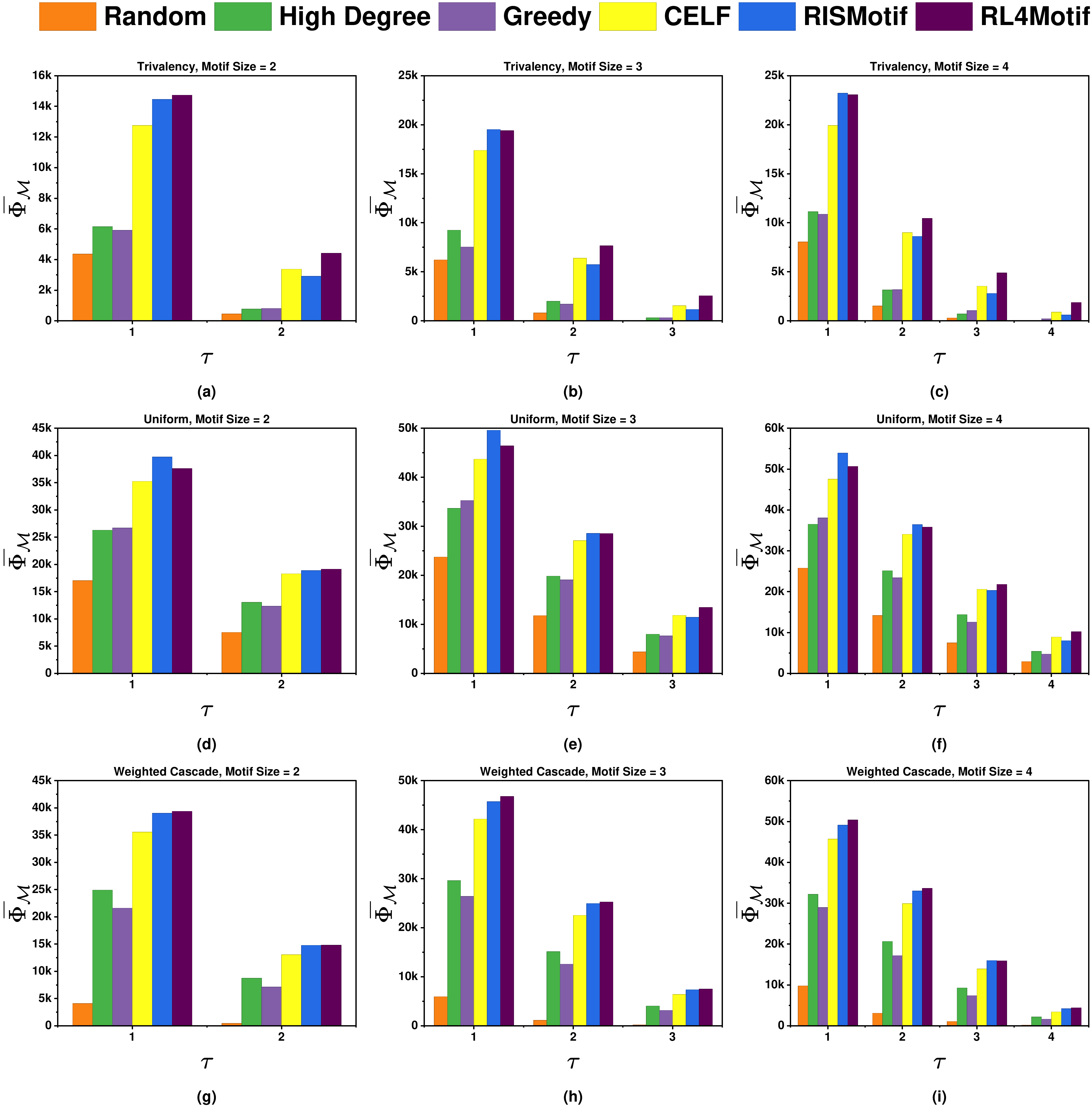}
  \caption{Average motif profit $\overline{\Phi}_{\mathcal{M}}$ versus motif threshold $\tau$ for all motif sizes (\textit{Facebook})}
  \label{Fig:MotifThresholdFacebook}
\end{figure}

\begin{figure}[!ht]
  \centering
  \includegraphics[width=1.0\textwidth]{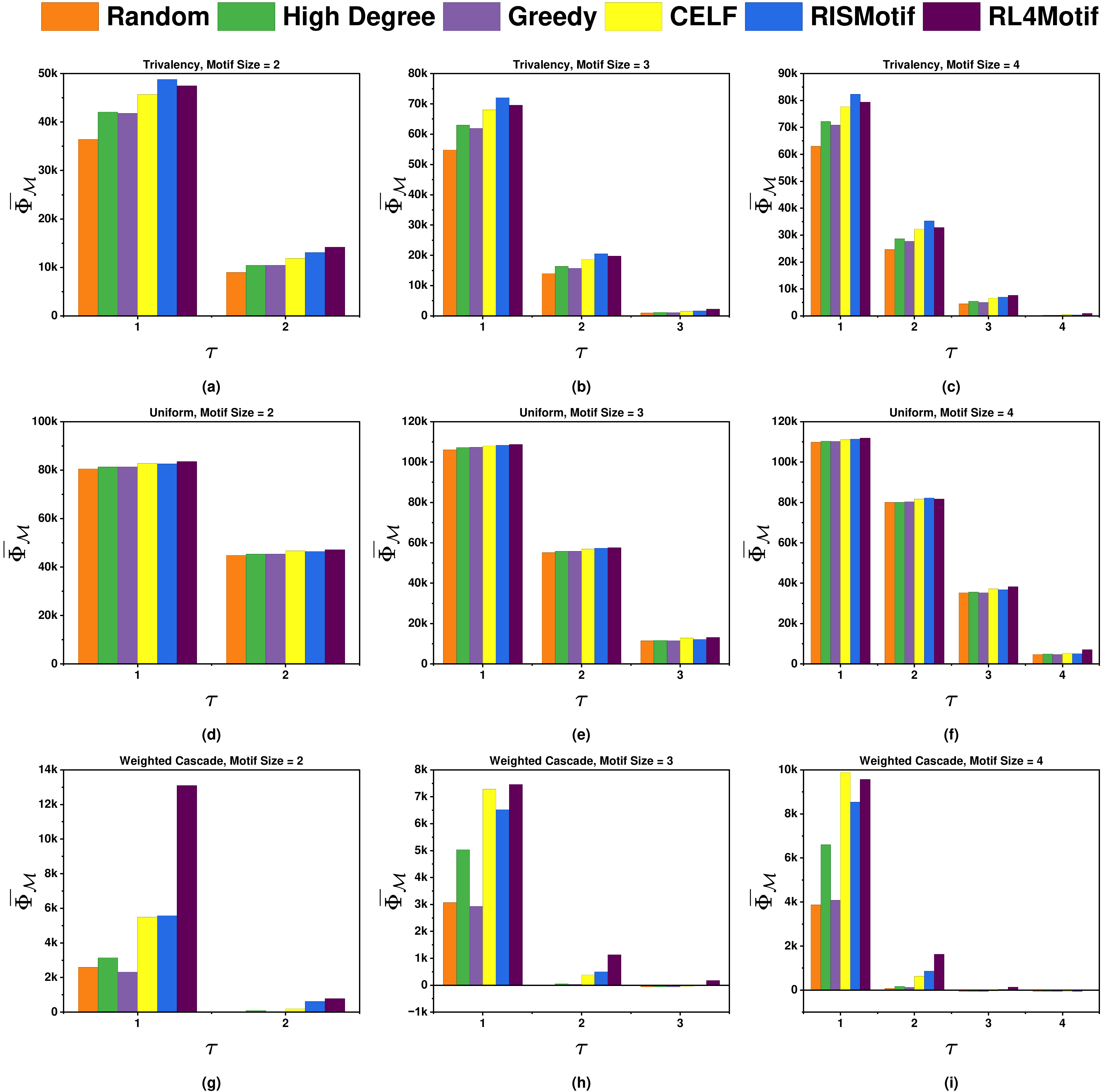}
   \caption{Average motif profit $\overline{\Phi}_{\mathcal{M}}$ versus motif threshold $\tau$ for all motif sizes (\textit{Wikivote})}
  \label{Fig:MotifThresholdWikivote}
\end{figure}

At a fixed threshold, larger motifs consistently yield higher profit under all probability settings, and this advantage generally becomes stronger as the threshold increases. This trend is observed across datasets, although its magnitude depends on the probability settings and network structure.
\\ \textbf{Trivalency.}
At $\tau=1$, size-4 motifs yield $14\%$ to $67\%$ higher RL4Motif profit than size-2 motifs. The largest gain occurs on Wikivote (Figure~\ref{Fig:MotifThresholdWikivote}(a) to (c)). There the profit increases from $47484$ to $79435$, which is $67\%$. At $\tau=2$ the difference becomes much larger. It ranges from $87\%$ to $172\%$. On Congress, for example, the profit rises from $1971$ for size-2 motifs to $5369$ for size-4 motifs, which is $172\%$ (Figure~\ref{Fig:MotifThresholdCongress}). The benefit of considering larger motifs therefore becomes more evident as the activation requirement becomes stricter.
\\ \textbf{Uniform.}
Under the uniform setting, the effect of motif size is smaller at low thresholds. At $\tau=1$, size-4 motifs provide only a $1\%$ to $3\%$ improvement over size-2 motifs on Congress and Euemail. The relatively strong and uniform propagation already activates a large proportion of the reachable motifs there. The gain is substantially larger on Facebook and Wikivote, where it reaches $34\%$ to $35\%$ (Figures~\ref{Fig:MotifThresholdFacebook} and \ref{Fig:MotifThresholdWikivote}). At $\tau=2$, the advantage of size-4 motifs increases on all datasets to $17\%$ to $87\%$. Motif size therefore becomes more important once the threshold becomes harder to satisfy.
\\ \textbf{Weighted cascade.}
The effect is strongest under the weighted cascade setting. At $\tau=1$, size-4 motifs yield $28\%$ to $52\%$ higher profit than size-2 motifs on Congress, Euemail, and Facebook. At $\tau=2$, the improvement increases sharply to a range of $110\%$ to $187\%$. This is the largest range among the three settings. On Euemail, for instance, the profit increases from $1553$ for size-2 motifs to $4462$ for size-4 motifs, which is $187\%$ (Figure~\ref{Fig:MotifThresholdEuemail}). The only exception is Wikivote at $\tau=1$. There the weighted cascade setting is close to saturation, and the profits of the different motif sizes remain similar.

The observed trend follows directly from the definition of the motif profit. An influenced motif contributes the benefits of all its member nodes. Larger motifs therefore have a greater potential contribution to the objective. In addition, for the same threshold $\tau$, the required number of influenced nodes is a smaller fraction of a larger motif. Larger motifs are therefore relatively easier to satisfy, and they contribute more profit, particularly at higher thresholds. Across all motif sizes and probability settings, RL4Motif achieves the highest profit, and RISMotif consistently ranks second.
\subsubsection{RQ4: Learning Versus Non-Learning}
RL4Motif is the only learning-based algorithm in this paper. It learns a seed-selection policy by reinforcement learning. The other five algorithms are non-learning-based. RISMotif selects seeds from sampled reverse-reachable sets, CELF and Greedy use simulation-based greedy selection, and High Degree and Random are fixed heuristics. We therefore compare RL4Motif against the \emph{best} non-learning algorithm at every data point.
\\ \textbf{Performance across budgets.}
RL4Motif earns the highest profit at $100$ of the $120$ budget instances. RISMotif is the best method at the remaining $20$. On the Facebook dataset under the trivalency setting at budget $100$, RL4Motif earns $14343$ against $12233$ for the best non-learning algorithm, which is RISMotif. This is a surplus of $17.2\%$ (Figure~\ref{Fig:FacebookMeanProfit}(a)). The surplus is largest on the Wikivote dataset under the weighted cascade setting (Figure~\ref{Fig:WikivoteMeanProfit}(c)). At budget $40$, RL4Motif earns $3831$ against $2179$ for the best non-learning algorithm, which is CELF. This is a surplus of $75.8\%$. At budget $100$ it still leads by $43.4\%$, with $5678$ against $3960$.
\\ \textbf{Performance across motif sizes and thresholds.}
The advantage of RL4Motif grows exactly as the problem gets harder. RL4Motif is first at $24$ of $36$ instances at $\tau=1$, at $25$ of $36$ at $\tau=2$, at $21$ of $24$ at $\tau=3$, and at all $12$ of $12$ at $\tau=4$. Its median surplus over the best non-learning algorithm rises from $0.5\%$ at $\tau=1$ to $1.4\%$, $4.2\%$, and $33.5\%$ at $\tau=2$, $3$, and $4$.
The size-4 motifs at $\tau=4$ show why learning matters. On Facebook under trivalency, RL4Motif earns $1887$ while the best non-learning algorithm, CELF, earns $896$, which is $110.7\%$ (Figure~\ref{Fig:MotifThresholdFacebook}). On Wikivote under trivalency it earns $958$ against $541$, which is $77.1\%$ (Figure~\ref{Fig:MotifThresholdWikivote}). On Euemail under weighted cascade it earns $677$ against $463$ for High Degree, which is $46.4\%$ more (Figure~\ref{Fig:MotifThresholdEuemail}). On Congress under weighted cascade it earns $762$ against $567$, which is $34.4\%$ more (Figure~\ref{Fig:MotifThresholdCongress}). The near-saturated Wikivote weighted cascade instance at size $3$ and $\tau=3$ is also telling. RL4Motif still earns a positive $177.8$ there, while every non-learning algorithm loses the budget for no profit. The best of them is RISMotif at $-18.8$ (Figure~\ref{Fig:MotifThresholdWikivote}).
\\ \textbf{Understanding the cause of the difference in performance.}
At loose thresholds, almost any well-spread seed set influences the motifs. The learned policy and the non-learning selections then nearly coincide, and the algorithms are within a few percent of each other. At tight thresholds, a motif pays only if enough of its members activate together. The non-learning algorithms score seeds by reach or coverage rather than by learned motif value. They therefore waste budget on nodes that activate members of many motifs but complete few. The learned policy places seeds so that motifs are completed. This is why the surplus explodes at $\tau=4$ while no loss exceeds $7.1\%$.

\subsubsection{RQ5: Execution Time}
\begin{figure}[t]
  \centering
  \includegraphics[width=1.0\textwidth]{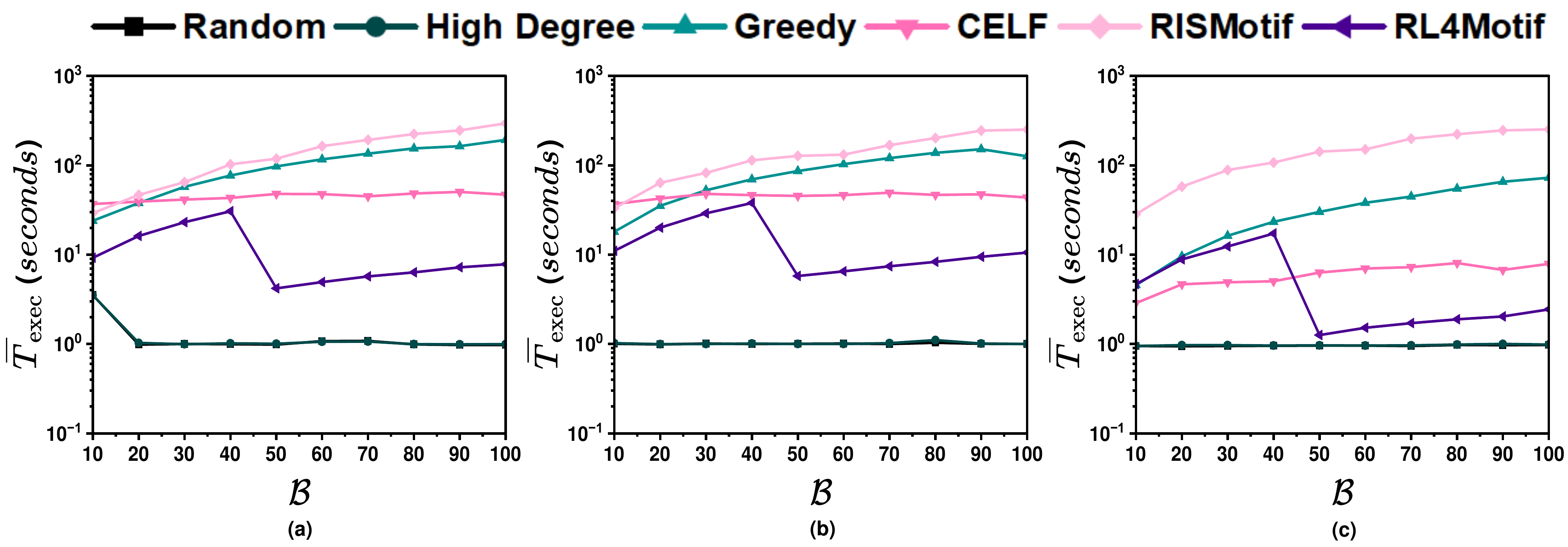}
   \caption{Average execution time $\overline{T}_{\mathrm{exec}}$ in seconds versus budget $\mathcal{B}$ (\textit{Email-Eu-Core}): (a) trivalency, (b) uniform, (c) weighted cascade}
  \label{Fig:MeanMotifTimeEuemail}
\end{figure}

\begin{figure}[t]
  \centering
  \includegraphics[width=1.0\textwidth]{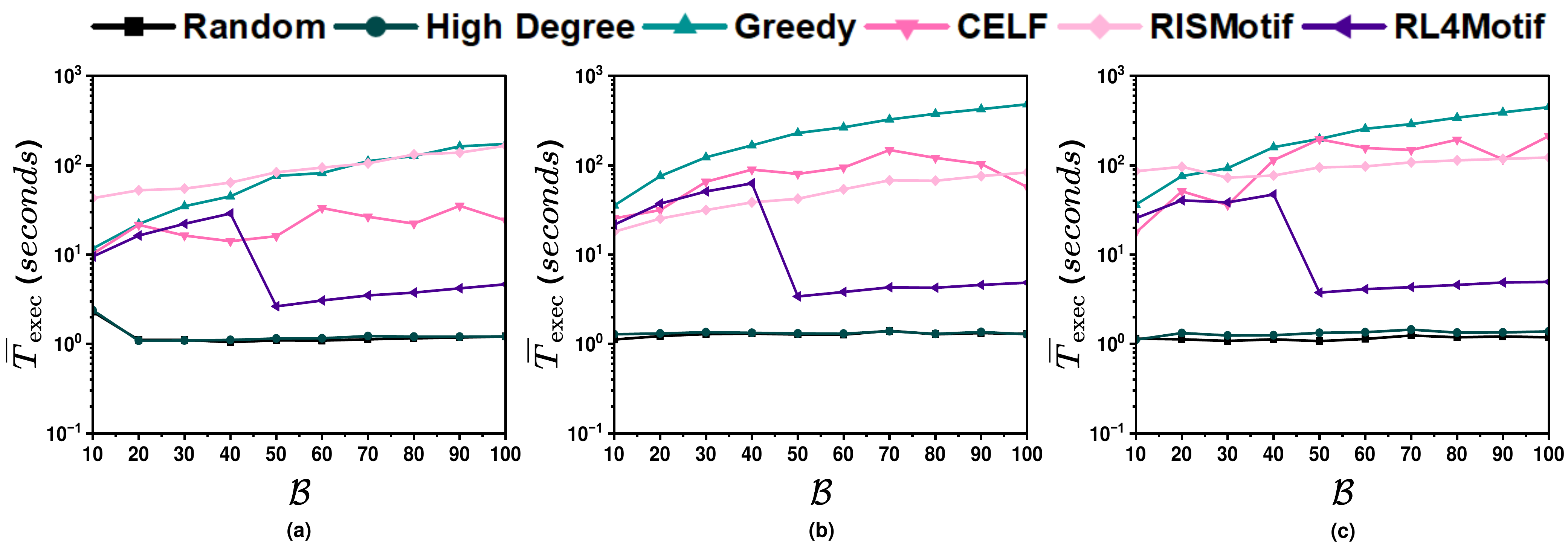}
   \caption{Average execution time $\overline{T}_{\mathrm{exec}}$ in seconds versus budget $\mathcal{B}$ (\textit{Facebook}): (a) trivalency, (b) uniform, (c) weighted cascade}
  \label{Fig:MeanMotifTimeFacebook}
\end{figure}

\begin{figure}[t]
  \centering
  \includegraphics[width=1.0\textwidth]{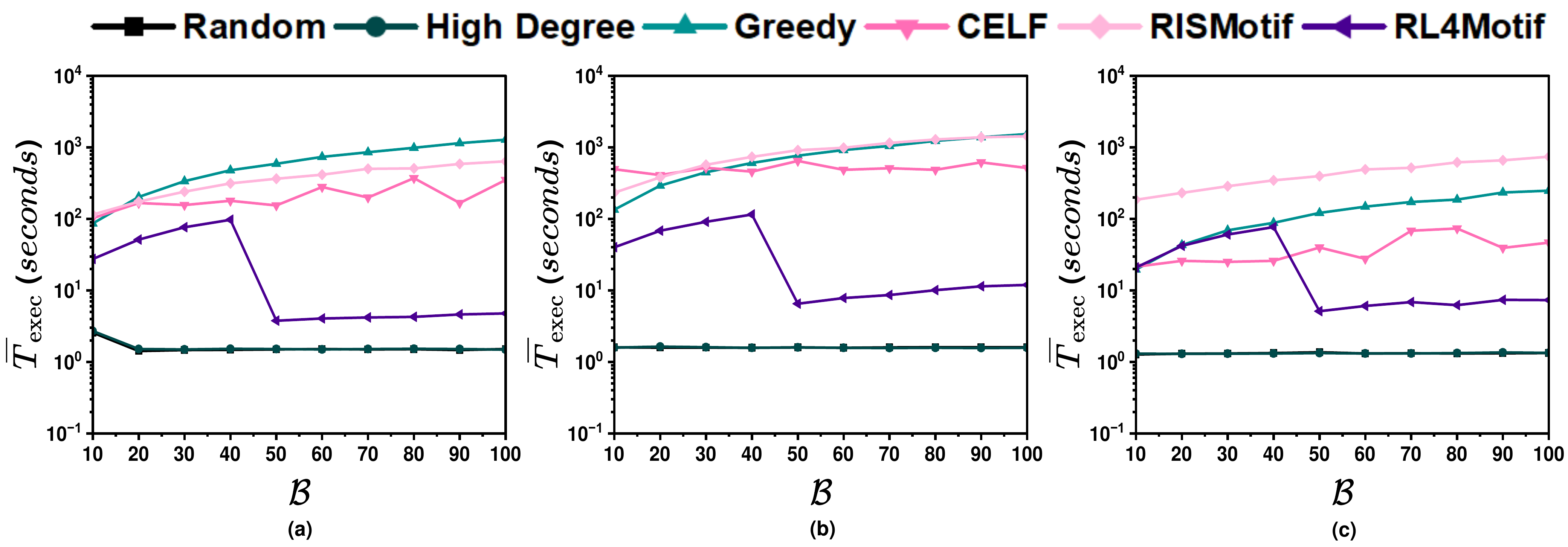}
   \caption{Average execution time $\overline{T}_{\mathrm{exec}}$ in seconds versus budget $\mathcal{B}$ (\textit{Wikivote}): (a) trivalency, (b) uniform, (c) weighted cascade}
  \label{Fig:MeanMotifTimeWikivote}
\end{figure}

Figures \ref{Fig:MeanMotifTimeEuemail} to \ref{Fig:MeanMotifTimeWikivote} show the average execution time $\overline{T}_{\mathrm{exec}}$ in seconds as a function of the budget. For each budget, the reported value is averaged over all motif sizes and thresholds. The Random and High Degree baselines finish in about $1$ to $3$ seconds everywhere. This speed has little value because they earn far less profit, as \textbf{RQ1} showed. The meaningful comparison is among the methods that optimize the motif profit, namely Greedy, CELF, RISMotif, and RL4Motif. The Congress dataset is omitted from these figures. It is the smallest network, every method finishes on it quickly, and its time curves follow the same pattern as the other three datasets.

The simulation-based methods become expensive as the budget grows. Their cost rises steadily because every added seed triggers further evaluations. From budget $10$ to budget $100$, the average time of Greedy grows by $7$ to $16$ times. The mean time of RISMotif grows by $1.4$ to $10.1$ times across the nine dataset and setting pairs. The largest network pays the highest price. On the Wikivote dataset under the uniform setting, RISMotif needs $1432.1$ seconds at budget $100$ and Greedy needs $1546$ seconds, which is about $24$ minutes for a single instance  (Figure~\ref{Fig:MeanMotifTimeWikivote}(b)).

RL4Motif shows a different and characteristic shape. Its curve has two regimes. For budgets up to $\mathcal{B}_0 = 40$, the inference runs the two additional variants \textsc{Hybrid}$(2w,2R_{cand})$ and \textsc{TwoStage}, so the time grows with the budget and reaches $17.2$ to $115.5$ seconds at budget $40$ depending on the dataset and setting. Above $\mathcal{B}_0$ only the two cheap variants run, and the time drops sharply. Across all nine dataset and setting pairs, the average time for budgets from $50$ to $100$ lies between $1.8$ and $9.4$ seconds. The curve is then almost flat. From budget $50$ to budget $100$ the average time of RL4Motif grows by at most $1.9$ times, while the budget doubles. The reason is structural. The trained network $Q_\theta$ is reused at every budget, each pick scores only a shortlist of at most $|\mathcal{W}| \le 2w$ candidates, and the incremental BFS reuses the reach of the current seed set instead of re-simulating it.

The resulting gap at large budgets is one to two orders of magnitude. At budget $100$, RL4Motif is faster than RISMotif by $37.7$ times on Email-Eu-Core under trivalency ($7.8$ against $294.7$ seconds, Figure~\ref{Fig:MeanMotifTimeEuemail}(a)), by $103.6$ times on Email-Eu-Core under weighted cascade (Figure~\ref{Fig:MeanMotifTimeEuemail}(c)), by $35.5$ times on Facebook under trivalency (Figure~\ref{Fig:MeanMotifTimeFacebook}(a)), and by $134.3$ times on Wikivote under trivalency ($4.8$ against $640.7$ seconds, Figure~\ref{Fig:MeanMotifTimeWikivote}(a)). Against Greedy the same comparison reaches $269.8$ times on Wikivote under trivalency. The advantage is largest exactly where the networks are largest and the simulation-based methods are slowest.

Across time measurements of all datasets, RL4Motif is the fastest profit-optimizing method at $671$ instances, which is $82.9\%$. CELF is fastest at $106$ instances, RISMotif at $26$, and Greedy at $7$. RL4Motif is faster than RISMotif at $781$ of the $810$ instances. The only exceptions are $29$ Facebook instances under the uniform setting at budgets up to $40$, where the two-stage candidate evaluation makes RL4Motif up to $2.6$ times slower than RISMotif. These are exactly the instances where the extra small-budget variants are active, and even there the absolute times stay below $94$ seconds.

These times cover the inference of Algorithm~\ref{Algo:Inference}. The value network is trained once per instance, and this one-time cost is not included in the reported values. Training one agent takes about $380$ seconds on Congress, $673$ seconds on Email-Eu-Core, $2374$ seconds on Facebook, and $6738$ seconds on Wikivote at the median, and this one-time cost is amortized over all ten budget queries answered by the same trained network. Taken together with \textbf{RQ1}, the picture is favorable for both proposed methods. RISMotif reaches competitive profit with a predictable simulation budget. RL4Motif matches or exceeds that profit and, once trained, answers a query in seconds where the simulation-based methods need minutes.

\section{Concluding Remarks and Future Research Directions} \label{Sec:Conclusion}
In this paper, we have studied the Motif-Oriented Profit Maximization (MOPM) Problem. Given a social network with the selection cost of the nodes, a set of motifs with their benefit values and activation thresholds, and a budget, the problem asks for a seed set within the budget such that the profit earned from the influenced motifs is maximum. We showed that the problem is NP-hard and that its objective is neither monotone nor submodular. We proposed two solution approaches, namely \textit{RISMotif}, a reverse reachable set-based method, and \textit{RL4Motif}, a deep reinforcement learning-based method, and we analyzed their time and space requirements.

We evaluated the two approaches against the CELF, Greedy, High Degree and Random baselines on four real-world datasets under the trivalency, uniform and weighted cascade settings. RL4Motif earns the highest profit at $100$ of the $120$ budget instances, and RISMotif at the remaining $20$; no baseline earns the highest profit at any budget. A higher threshold reduces the profit, and the advantage of RL4Motif is largest at the highest threshold. Once trained, RL4Motif answers a query in seconds, and at the budget $100$ it is up to $134$ times faster than RISMotif.

The study has some limitations. The motifs are vertex-disjoint, the benefit of a motif is the sum of the benefits of its members, and a separate agent is trained for each configuration. In the future, we plan to study overlapping motifs and motif benefits that are not additive, and to train a single agent that can be transferred across motif sizes, thresholds and networks.

\backmatter


\section*{Declarations}
\bmhead{Funding} The author Poonam Sharma's institute scholarship is funded by the Ministry of Education (MoE), Government of India.  
\bmhead{Conflict of interest} The authors have no competing interests to declare that are relevant to the content of this article.
\bmhead{Data availability} All four datasets used in this study are publicly available from the Stanford Large Network Dataset Collection at \url{https://snap.stanford.edu/data/}.
\bmhead{Code availability} The implementation of the proposed and baseline methods is available at \url{https://github.com/PoonamSharma-PY/MotifProfitJournal.git}.
\bmhead{Author contributions} Both authors contributed to the conception and the design of the study. Poonam Sharma implemented the methods and performed the experiments. Suman Banerjee supervised the work. They both wrote and revised the manuscript. Both authors read and approved the final manuscript.

\bibliography{paper}

\end{document}